\documentclass[aps,prd,reprint,amsmath,amssymb,nofootinbib]{revtex4-2}
\usepackage{microtype}
\usepackage{graphicx}
\usepackage[hidelinks]{hyperref}
\hypersetup{pdftitle={Symmetric hyperbolicity for Bondi--Sachs cone--worldtube evolution},
            pdfauthor={Jorge E. Santos}}

\makeatletter
\renewenvironment{widetext}{%
  \par\ignorespaces\onecolumngrid
  \vskip22\p@\prep@math@patch
}{%
  \par\vskip20.5\p@
  \twocolumngrid\global\@ignoretrue\@endpetrue
}
\makeatother

\allowdisplaybreaks[2]

\newcounter{paperresult}
\newcommand{\paperresult}[3]{%
  \par\noindent\hspace*{\parindent}%
  \refstepcounter{paperresult}\label{#2}%
  \textit{#1~\thepaperresult#3.}\quad\ignorespaces}

\begin{document}

\title{Symmetric hyperbolicity for Bondi--Sachs cone--worldtube evolution}
\author{Jorge E. Santos}
\email{jss55@cam.ac.uk}
\affiliation{Department of Applied Mathematics and Theoretical Physics, Centre for Mathematical Sciences,
University of Cambridge, Wilberforce Road, Cambridge CB3 0WA, United Kingdom}

\begin{abstract}
We construct a symmetric-hyperbolic formulation of the four-dimensional vacuum Einstein equations in Bondi--Sachs gauge, with or without a cosmological constant. We prescribe data on an outgoing null cone and on an inner timelike worldtube of fixed positive areal radius. The construction extends the Schwarzschild result to arbitrary smooth backgrounds. On a general background, the angular derivatives of the propagation speed and shift require us to evolve a second radial derivative of the angular metric as well as full angular gradients. We obtain an energy estimate in a norm of the metric and selected derivatives, and give boundary conditions that preserve the relations between the new variables and the metric. The full nonlinear equations admit a quasilinear version of the same reduction. For smooth compatible cone and worldtube data, the nonlinear reduced system has a unique local solution near the sphere where the cone meets the tube. The resulting metric solves the full Einstein equations when the supplementary equations hold on the worldtube.
\end{abstract}

\maketitle
\section{Introduction}
\label{sec:intro}

In the four-dimensional characteristic formulation of general relativity, the Einstein equations are evolved from one outgoing null hypersurface to the next \cite{Bondi1962,Sachs1962}. The angular metric carries the two gravitational degrees of freedom on each cone. Given this metric, a hierarchy of radial equations determines the other metric functions from their values on an inner boundary. This is useful, for example, in gravitational-wave extraction, where a spacelike evolution supplies data on a timelike worldtube and the characteristic evolution determines the exterior field \cite{Winicour2012}. Hyperboloidal evolution offers another way to reach future null infinity, using spacelike slices that extend to it. Recent three-dimensional tests use the BSSN/Z4 equations to evolve perturbations of Minkowski spacetime \cite{VanoVinuales2026}.

\begin{figure}[t]
  \centering
  \includegraphics[width=\columnwidth]{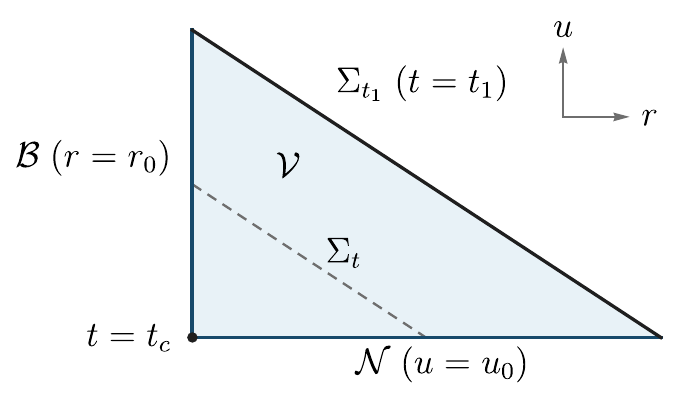}
  \caption{The region $\mathcal V$ in the $(r,u)$ plane. Each point represents a cut $\mathcal S_{u,r}$. The outgoing null cone $\mathcal N$ and the timelike worldtube $\mathcal B$ supply the initial and boundary data. They meet at the sphere marked by the dot. The spacelike slices satisfy $t=u+r/\lambda$. The dashed line shows an intermediate slice $\Sigma_t$, and the upper boundary is $\Sigma_{t_1}$.}
  \label{fig:cone-worldtube}
\end{figure}

Characteristic evolution is also widely used in asymptotically anti-de Sitter (AdS) spacetimes. In many of these simulations the slices are ingoing null hypersurfaces, and the field equations again form a hierarchy of radial equations \cite{CheslerYaffe2014}. Examples include gravitational shock collisions in five dimensions \cite{CheslerYaffe2011} and turbulent black holes in four dimensions \cite{AdamsCheslerLiu2014}. Here we consider the continuum evolution on a finite region outside a worldtube of fixed areal radius $r_0>0$. Figure~\ref{fig:cone-worldtube} shows the region used for the energy estimate.

An energy estimate for this problem depends on how one writes the evolution equations. Giannakopoulos, Hilditch and Zilh\~ao found a Jordan block in the principal symbol of the usual first-order reductions of Bondi-like systems \cite{Giannakopoulos2020}. In a simple example, an angular derivative of one field sources a second field with the same radial transport speed. The second field can then grow in proportion to the angular frequency, even at fixed amplitude of the first field. Convergence tests in full general relativity show how this growth affects characteristic evolutions with high-frequency perturbations \cite{Giannakopoulos2022}. Gundlach found the corresponding obstruction in the second-order equations \cite{Gundlach2024}. It is therefore important to specify which derivatives of the metric the estimate is to control.

There is a substantial literature on first-order formulations of the characteristic equations. Frittelli and Lehner used a characteristic canonical form to establish linear existence and uniqueness \cite{FrittelliLehner1999}, and G\'omez and Frittelli gave a quasilinear canonical form for the full system \cite{GomezFrittelli2003}. Frittelli obtained an energy estimate for part of the system linearised about Minkowski space \cite{Frittelli2005}. Gundlach included the remaining metric variable and constructed a symmetric-hyperbolic reduction about Schwarzschild by evolving selected first and second derivatives as separate variables \cite{Gundlach2024}. He proposed that this result should extend to perturbations of arbitrary backgrounds.

We extend Gundlach's construction to general four-dimensional backgrounds, with or without a cosmological constant. On Schwarzschild the radial speed of the ingoing null transport is constant across each cut, and the angular shift vanishes. On a general background both can vary across the cut. Differentiating the evolution equation in an angular direction then produces the two terms in the first line of Eq.~\eqref{eq:commXi2}. The first involves a second radial derivative of the angular metric perturbation. The second requires the full angular gradient of the transported field. The divergence used in Gundlach's reduction gives only part of that gradient.

We write $P$ for the radial derivative of the rescaled angular metric perturbation [Eq.~\eqref{eq:Pdef}]. We therefore evolve both the full angular gradient and the radial derivative of the trace-free part of $P$. Each of these fields couples to an angular derivative of a field governed by a radial equation. We use identities valid for derivatives of the metric to arrange these derivative couplings in a form that admits an explicit symmetriser. The identities are enforced by a separate, homogeneous system for the reduction constraints. In particular, data that satisfy the defining relations between the variables and the metric continue to satisfy them under the evolution.

On the initial cone we give the angular metric $h_{AB}$ with its determinant fixed. In the linear problem its perturbation determines all three fields in the initial energy flux, namely $P_{\langle AB\rangle}$, its radial derivative $R_{AB}$ and its angular gradient $\mathcal P_{CAB}$. Thus the data enter the estimate through a second radial derivative of the angular metric. At the timelike worldtube we give $h_{AB}$, $\beta$, $U^A$, $V$ and the radial derivative of the shift, or equivalently $Q_A$ as defined in Eq.~\eqref{eq:tubedata}. The remaining boundary condition has a simple origin. In the nonlinear variables, $\mathcal P$ is the angular derivative of $r\partial_r h$ and $S$ is the radial derivative of the angular gradient of $h$, both taken with the fixed angular connection. Commuting the two derivatives gives $S=\mathcal P/r_0$. The evolution supplies $\mathcal P$ at the tube, so this relation fixes the incoming field $S$.

Our linear estimate gives uniqueness and continuous dependence in the norm of the reduced variables. On Schwarzschild, the additional cone datum controlled relative to Gundlach's norm is $R$. For smooth compatible data we also obtain a unique nonlinear evolution near the sphere where the cone meets the tube. The reconstructed metric solves the full vacuum Einstein equations provided the three worldtube conservation laws in Eq.~\eqref{eq:tubecodazzi} hold.

In Sec.~\ref{sec:equations} we give the Bondi--Sachs equations and explain the difficulty with the usual reduction. Section~\ref{sec:linear-reduction} constructs the new variables and their equations. We then give the symmetriser, show that the constraints propagate, and derive the linear energy estimate. Sections~\ref{sec:nonlinear} and \ref{sec:ibvp} give the nonlinear formulation and the cone and worldtube data. The appendices contain the longer calculations and the proof of smooth existence from characteristic data.

\section{The Bondi--Sachs equations}
\label{sec:equations}

We take $u$ to label the outgoing null hypersurfaces and keep the angular coordinates fixed along their generators. The worldtube cuts each hypersurface in a two-sphere. The coordinate $r$ is chosen from the area element of these spheres, making it possible to specify the position of the tube by a single number $r_0$. We first give the field equations in these coordinates and then explain which terms complicate their first-order reduction.

\subsection{Metric, cuts and notation}

We write the metric in Bondi--Sachs form
\begin{equation}
  \begin{aligned}
  {\rm d}s^2={}&-\frac{V}{r}\,e^{2\beta}\,{\rm d}u^2-2e^{2\beta}\,{\rm d}u\,{\rm d}r\\
        &+r^2 h_{AB}\big({\rm d}x^A-U^A{\rm d}u\big)\big({\rm d}x^B-U^B{\rm d}u\big),
  \end{aligned}
  \label{eq:metric}
\end{equation}
where $x^A$ ($A,B,\ldots = 1,2$) are coordinates on the cuts $\mathcal S_{u,r}$ of constant $u$ and $r$,
and the Bondi condition fixes the determinant of $h_{AB}$ to that of the unit round metric $q_{AB}$,
\begin{equation}
  \begin{gathered}
  \det(h_{AB})=\det(q_{AB}),\\
  h^{AB}\partial_r h_{AB}=h^{AB}\partial_u h_{AB}=0 .
  \end{gathered}
  \label{eq:det}
\end{equation}
The metric induced on each two-dimensional cut is $g_{AB}=r^2h_{AB}$. Taking its determinant and using Eq.~\eqref{eq:det} gives $\det(g_{AB})=r^4\det(q_{AB})$, which fixes $r$ pointwise. The cut has area $4\pi r^2$, so $r$ is its areal radius. Throughout, $D_A$ is the Levi-Civita connection of $h_{AB}$ on each cut,
indices on a cut $\mathcal S$ are raised and lowered with $h_{AB}$, and $\mathcal R$ is the scalar curvature of $h_{AB}$. We write $D^2=D^AD_A$, $\sigma_{AB}=\partial_r h_{AB}$ and $|k|_h^2=h^{AB}k_Ak_B$ for an angular covector $k_A$. The shift with a lowered index is
$U_A \equiv h_{AB}U^B$. In determinants, $h$ and $q$ denote the angular metric matrices. Radial and retarded-time derivatives act on components at fixed $x^A$,
$\partial_r$, $\partial_u$; on tensors of $\mathcal S$ they do not commute with $D_A$, and the commutators
(Sec.~\ref{sec:commutators}) are the source of all the difficulties discussed in this paper.
We denote the trace-free symmetric part of a tensor on $\mathcal S$ by
$X_{\langle AB\rangle} = X_{(AB)} - \tfrac12 h_{AB} h^{CD}X_{CD}$.

The two future null normals to a cut are
\begin{equation}
  \ell = \partial_r , \qquad
  n = \partial_u - \frac{V}{2r}\,\partial_r + U^A\partial_A ,
  \label{eq:null-normals}
\end{equation}
and we define
\begin{equation}
\Xi \equiv 2n = 2\partial_u - \frac{V}{r}\partial_r + 2U^A\partial_A
\label{eq:transport-vector}
\end{equation}
for the transport operator in the evolution equations. Its angular term on tensors of the cuts uses the connection $D_A$, as in Eq.~\eqref{eq:Xi}. We use an outgoing null coordinate $u$ throughout.

We consider the Einstein equations with cosmological constant,
$E_{\mu\nu}\equiv R_{\mu\nu}[g]-\Lambda g_{\mu\nu}=0$, where $\mu,\nu$ are spacetime indices and $R_{\mu\nu}[g]$ is the spacetime Ricci tensor.

\subsection{The hierarchy}

The split of the equations follows from the two null directions. At a given $u$, the equations with two radial indices or one radial and one angular index give radial equations for $\beta$ and $U^A$. The angular trace gives the radial equation for $V$. The trace-free angular equation contains the retarded-time derivative of the angular metric, and supplies the data for the next cone. The supplementary Einstein equations will enter when we discuss which data may be supplied on the worldtube.

The following are identities, valid for any metric of the form \eqref{eq:metric}--\eqref{eq:det}; they express the
components of the Ricci tensor that are used in the characteristic algorithm.

\paragraph{The $\beta$-equation.} Since $g_{rr}=0$,
\begin{equation}
  E_{rr} = R_{rr} = \frac{4}{r}\,\partial_r\beta - \frac14\, h^{AC}h^{BD}\,\partial_r h_{AB}\,\partial_r h_{CD}.
  \label{eq:beta}
\end{equation}

\paragraph{The $U$-equation.} Since $g_{rA}=0$,

\begin{align}
  2r^2 E_{rA}=2r^2 R_{rA}={}&
  \partial_r\!\left(r^4e^{-2\beta}h_{AB}\,\partial_r U^B\right)\notag\\
  &-2r^4\,\partial_r\!\left(\frac{D_A\beta}{r^2}\right)
    +r^2\,D^B\partial_r h_{AB}.
  \label{eq:U}
\end{align}
Here $D^B\partial_r h_{AB} = h^{BC}D_C(\partial_r h_{AB})$, with $\partial_r h_{AB}$ regarded as a (trace-free) tensor on $\mathcal S$.

\paragraph{The $V$-equation.} Using $h^{AB}g_{AB} = 2r^2$,

\begin{align}
  -h^{AB}E_{AB}={}&2e^{-2\beta}\,\partial_rV-\mathcal R\notag\\
    &+2h^{AB}\!\left(D_AD_B\beta+D_A\beta\,D_B\beta\right)\notag\\
    &-\frac{e^{-2\beta}}{r^2}\,D_A\partial_r\!\left(r^4U^A\right)\notag\\
    &+\frac{r^4e^{-4\beta}}2\,h_{AB}\,\partial_rU^A\,\partial_rU^B
      +2\Lambda r^2 .
  \label{eq:V}
\end{align}
For example, in the usual time normalisation the Schwarzschild--anti-de Sitter solution has $h_{AB}=q_{AB}$, $\beta=0$, $U^A=0$ and $V=r-2M-\Lambda r^3/3$. Our local analysis requires no condition at the conformal boundary.

\paragraph{The evolution equation.} The trace-free part of $E_{AB}$ is
\begin{equation}
  e^{2\beta}\,E_{\langle AB\rangle} = \mathcal E_{\langle AB\rangle},
  \label{eq:ev}
\end{equation}
with

\begin{align}
  \mathcal E_{AB}\equiv{}&
    r\,\partial_r\!\left(r\,\partial_u h_{AB}\right)
    -\tfrac12\,\partial_r\!\left(rV\partial_r h_{AB}\right)\notag\\
    &-2e^\beta D_AD_Be^\beta
      +h_{CA}\,D_B\partial_r\!\left(r^2U^C\right)\notag\\
    &-\tfrac12\,r^4e^{-2\beta}\,h_{AC}h_{BD}\,\partial_rU^C\partial_rU^D\notag\\
    &+\tfrac{r^2}{2}\,\partial_r h_{AB}\,D_CU^C
      +r^2\,U^C D_C\partial_r h_{AB}\notag\\
    &-r^2\,\partial_r h_{AD}\,h^{CD}\!\left(D_CU_B-D_BU_C\right).
  \label{eq:evE}
\end{align}
(The cosmological constant does not enter the trace-free part, because $g_{\langle AB\rangle}=0$.)

\paragraph{Remarks.}
(i) Equations \eqref{eq:beta}, \eqref{eq:U}, \eqref{eq:V} contain no $u$-derivatives: on a null hypersurface
$u=\text{const}$ they are ordinary differential equations in $r$ for $\beta$, for $U^A$ (through the intermediate
variable $r^4e^{-2\beta}h_{AB}\partial_rU^B$) and for $V$, given $h_{AB}$.
(ii) In \eqref{eq:evE} the $u$-derivative appears only in the combination $r\partial_r(r\partial_u h_{AB})$, and $V$
only through $-\tfrac12\partial_r(rV\partial_rh_{AB})$; combined they form $\tfrac12\, r\,\partial_r\!\big(r\,\Xi h_{AB}\big)$
up to terms with at most one derivative of $h_{AB}$ (e.g.\ $-\tfrac12 V\partial_r h_{AB}$) and the $U^A$-advection, which is
supplied by the term $r^2U^CD_C\partial_rh_{AB}$, i.e.\ the outgoing derivative of the ingoing derivative of the shear.
This is the structure that the first-order reduction must respect.
(iii) Once $E_{rr}$, $E_{rA}$ and $E_{AB}$ vanish, the radial component of the contracted Bianchi identity gives $E_{ur}=0$ for $r>0$. The other components give radial equations for $E_{uA}$ and $E_{uu}$. These three supplementary equations therefore hold on each cone if they hold where it meets the worldtube~\cite{Winicour2011}.

Appendix~\ref{sec:linearisation} gives the linearisation of these equations about a general Bondi--Sachs background.

\subsection{Why the usual first-order reduction fails}
\label{sec:obstruction}

\subsubsection{Hyperbolicity of first-order systems}

Let $\mathbf w$ be a vector of variables obeying a linear first-order system $\mathbf C^\mu\partial_\mu\mathbf w = \mathbf L\mathbf w$.
Freeze the coefficients at a point, and let $t$ be a function with $\mathbf C^t\equiv\mathbf C^\mu\partial_\mu t$ invertible. In coordinates adapted to $t$, use a spatial covector $\xi$ with $\xi_t=0$ and set $\mathbf C_{\rm ev}(\xi)=(\mathbf C^t)^{-1}\mathbf C^\mu\xi_\mu$.
The system is \emph{weakly hyperbolic} if $\mathbf C_{\rm ev}(\xi)$ has real eigenvalues for all spatial $\xi$. Strong hyperbolicity also requires $\mathbf C_{\rm ev}(\xi)$ to have a diagonalising matrix whose condition number is bounded uniformly in the direction of $\xi$. The system is \emph{symmetric hyperbolic} if a positive definite matrix $\mathbf H$, independent of $\xi$, makes each $\mathbf H\mathbf C^\mu$ symmetric and $\mathbf H\mathbf C^t$ positive.
Strong hyperbolicity is necessary for an $L^2$ estimate uniform in frequency. Symmetric hyperbolicity gives such a norm directly, as in
Sec.~\ref{sec:consequences}. For systems of higher order the notion is defined through a choice of weights~\cite{Gundlach2024}.
Here we only use first-order reductions.

\subsubsection{A Jordan block in the radial equations}

The hierarchy of Sec.~\ref{sec:equations} consists of equations in $r$ (for $\beta$, $U$, $V$) and one transport equation (for
$h_{AB}$). The first-order reductions inherit this split. We call the fields that obey radial equations right-movers and those transported along $\Xi$ left-movers.
The difficulty is that the $V$-equation contains \emph{second angular derivatives} of the other metric functions.

To see the consequence in the simplest setting, linearise about Minkowski space: $\beta = 0$, $U^A = 0$, $V = r$, $h_{AB} = q_{AB}$
(the unit sphere), so that $\sigma_{AB} = 0$. Equations \eqref{eq:lbeta} and \eqref{eq:lV} then give
\begin{align}
  \partial_r\tilde\beta &= 0, \label{eq:mink1}\\
  \partial_r\tilde V &= -D^2\tilde\beta + \tfrac12 D^AD^B\tilde h_{AB} + \frac1{2r^2}D_A\partial_r\big(r^4\tilde U^A\big) + 2\tilde\beta\,,
  \label{eq:mink2}
\end{align}
where a tilde denotes a first-order perturbation. To see which angular derivatives survive in \eqref{eq:mink2}, write $T_A=D_A\tilde\beta$, $K_{CAB}=D_C\tilde h_{AB}$ and $Q_A=r^4q_{AB}\partial_r\tilde U^B-2r^2T_A$. The shift term then gives
\[
  \frac{D_A\partial_r(r^4\tilde U^A)}{2r^2}
  =2rD_A\tilde U^A+\frac{D^AQ_A}{2r^2}+D^AT_A .
\]
The last term cancels $-D^2\tilde\beta$. The remaining derivatives of $K$ and $Q$ enter through the combination $\mathfrak q_A=Q_A+r^2q^{BC}K_{BAC}$.

In the reduction using the metric and its first derivatives, write $\simeq$ for equality up to terms algebraic in these variables, including $D_B\tilde U^A$. Set $P_{AB}=\partial_r(r\tilde h_{AB})$. The radial shift equation gives $\partial_rQ_A\simeq-rD^BP_{AB}$, and differentiating the definition of $K$ gives $\partial_rK_{CAB}\simeq D_CP_{AB}/r$. The derivatives of $P$ therefore cancel in $\partial_r\mathfrak q$, leaving
\begin{equation}
  \partial_r\mathfrak q_A\simeq0,\qquad
  \partial_r\tilde V\simeq\frac{1}{2r^2}D^A\mathfrak q_A .
  \label{eq:mink3}
\end{equation}
At principal order these equations close on $(\tilde V,\mathfrak q_A)$. Freeze the coefficients at $r=r_*$ and take a spatial covector $\xi=\rho\,{\rm d}r+k_A\,{\rm d}x^A$ in the coordinates $(t,r,x^A)$, with $t=u+r/\lambda$ and $\lambda>1/2$. The induced matrix $\lambda^{-1}\mathbf C_{\rm ev}(\xi)$ on this closed pair is
\begin{equation}
  \begin{pmatrix}\rho&-k^A/(2r_*^2)\\0&\rho\,I_2\end{pmatrix},
  \label{eq:jordan}
\end{equation}
where $I_2$ is the identity on the two angular components of $\mathfrak q_A$. For $k_A\ne0$ the eigenvalue $\rho$ has algebraic multiplicity three and only two independent eigenvectors. Since the equations for these fields close, this Jordan block rules out strong hyperbolicity of the full reduction. A longitudinal Fourier mode of $\mathfrak q$ drives $\tilde V$ at a rate proportional to $|k|_h$, so an estimate that counts both at the same differential order cannot be uniform in angular frequency~\cite{Giannakopoulos2020,Gundlach2024}.

\subsubsection{Choice of variables}

For perturbations of Schwarzschild, Gundlach dealt with this difficulty by introducing selected second derivatives as variables \cite{Gundlach2024}. Once derivatives of $T$, $K$ and $Q$ have their own names and equations, the radial equation for $\tilde V$ contains them without differentiating them. Thus high angular frequencies in the source are counted in the norm of the data. The price is that one must now find equations for these additional variables and establish an energy estimate for the enlarged system.

For Schwarzschild in outgoing Bondi coordinates, the transport coefficients in Eq.~\eqref{eq:transport-vector} have $V/r=1-2M/r$ and $U^A=0$. Hence $D_A(V/r)=0$ and $D_AU^C=0$, and the first two terms of the commutator \eqref{eq:commXi2} vanish. On a general background the terms $D_A(V/r)\,\partial_rP_{BC}$ and $-2(D_AU^E)D_EP_{BC}$ can both be present. The radial derivative $\partial_rP_{BC}$ is absent from Gundlach's variables, and the divergence of $P$ does not determine the second term pointwise. This is where the same variables cease to give a closed local system. There is a further issue with full gradients. In the reduced system their components are independent, so the principal part must control arrays which would not arise from differentiating any metric perturbation. We use identities among genuine derivatives to modify the equations by multiples of the reduction constraints. The new equations agree with the old ones for metric perturbations, and the modification gives the symmetry needed for an energy estimate.

\section{First-order reduction of the linearised equations}
\label{sec:linear-reduction}

We retain the radial hierarchy. Our starting point is the transport equation for $\partial_r(r\tilde h_{AB})$. We first compute what happens when this equation is differentiated. We then use those terms to choose the variables and to decide where their defining relations should be used in the equations. This last choice also determines the evolution of violations of the defining relations.


\subsection{Commuting transport and angular derivatives}
\label{sec:commutators}

A first-order reduction introduces angular derivatives of the evolved fields as new variables. Their equations
are obtained by commuting the radial derivative $\partial_r$ and the transport operator $\Xi$ past $D_A$.
Any first derivative of a variable produced by a commutator is \emph{principal} in the first-order system,
whatever its background coefficient. This section computes these commutators.

\paragraph{Conventions.} On tensors of $\mathcal S$ we let $\partial_r$ and $\partial_u$ act on components at fixed $x^A$.
We define the transport of a tensor $Y_{B_1\cdots B_k}$ on $\mathcal S$ by
\begin{equation}
  \begin{aligned}
  \Xi\,Y_{B_1\cdots B_k}\equiv{}&2\,\partial_u Y_{B_1\cdots B_k}
     -\frac{V}{r}\,\partial_r Y_{B_1\cdots B_k}\\
     &+2U^C D_C Y_{B_1\cdots B_k},
  \end{aligned}
  \label{eq:Xi}
\end{equation}
On a scalar $f$, this is the directional derivative $\Xi f=2n^\mu\partial_\mu f$, with $n$ the ingoing null normal defined in Eq.~\eqref{eq:null-normals}. For tensors of the cuts, the angular term uses $D_C$.\footnote{Using $2\mathcal L_U$ in place of $2U^CD_C$ adds terms proportional to $DU$ that contain no derivatives of the transported tensor.}
To commute $\Xi$ with $D_A$, we need the variations of the connection of the cuts. We denote its radial variation by $\Sigma$ and its retarded-time variation by $\Theta$:
\begin{widetext}
\begin{align}
  \Sigma^C{}_{AB} &\equiv \partial_r\Gamma^C{}_{AB} = \tfrac12\, h^{CD}\left(D_A\sigma_{DB} + D_B\sigma_{DA} - D_D\sigma_{AB}\right),
  &\sigma_{AB} &= \partial_r h_{AB},\\
  \Theta^C{}_{AB} &\equiv \partial_u\Gamma^C{}_{AB} = \tfrac12\, h^{CD}\left(D_A\tau_{DB} + D_B\tau_{DA} - D_D\tau_{AB}\right),
  &\tau_{AB} &= \partial_u h_{AB}.
\end{align}
\end{widetext}
Both are traceless, $\Sigma^A{}_{AB} = \Theta^A{}_{AB} = 0$, because $\det h_{AB}$ is independent of $r$ and $u$.
In two dimensions the curvature of $\mathcal S$ is
$\mathcal R^E{}_{BCA} = \tfrac12\mathcal R\left(\delta^E{}_C h_{BA} - \delta^E{}_A h_{BC}\right)$, with
$[D_C,D_A]v_B = -\mathcal R^E{}_{BCA}v_E$.

\paragraph{Radial commutator.} For a scalar $f$ and tensors $v_B$, $Y_{BC}$ on $\mathcal S$,
\begin{widetext}
\begin{equation}
  [\partial_r, D_A]\, f = 0, \qquad
  [\partial_r, D_A]\, v_B = -\Sigma^C{}_{AB}\, v_C, \qquad
  [\partial_r, D_A]\, Y_{BC} = -\Sigma^E{}_{AB}\, Y_{EC} - \Sigma^E{}_{AC}\, Y_{BE}.
  \label{eq:commr}
\end{equation}
\end{widetext}
\emph{Proof.} $D_A v_B = \partial_A v_B - \Gamma^C{}_{AB}v_C$, and $\partial_r$ commutes with $\partial_A$. The variation of the
Christoffel symbols under $h\to h + \sigma\,{\rm d}r$ is the standard one. $\square$

The radial commutator therefore produces no derivatives of the variables, only the algebraic terms $\Sigma\cdot v$.
\emph{Radial ODEs for angular gradients are harmless.}

\paragraph{Transport commutator.} For a scalar,
\begin{equation}
  [\Xi, D_A]\, f = D_A\!\left(\frac Vr\right)\partial_r f - 2\,(D_AU^C)\,D_C f ,
  \label{eq:commXi0}
\end{equation}
and for a covector,
\begin{widetext}
\begin{align}
  [\Xi, D_A]\, v_B ={}& D_A\!\left(\frac Vr\right)\partial_r v_B - 2\,(D_AU^C)\,D_C v_B
   + \left(-2\Theta^C{}_{AB} + \frac Vr\,\Sigma^C{}_{AB}\right) v_C \nonumber\\
   & - \mathcal R\left(h_{AB}\,U^Cv_C - U_B v_A\right).
  \label{eq:commXi1}
\end{align}
For a rank-2 tensor every index contributes its own $\Theta$-, $\Sigma$- and curvature term:
\begin{align}
  [\Xi, D_A]\, Y_{BC} ={}& D_A\!\left(\frac Vr\right)\partial_r Y_{BC} - 2\,(D_AU^E)\,D_E Y_{BC}
  + \left(-2\Theta^F{}_{AB} + \frac Vr\,\Sigma^F{}_{AB}\right)Y_{FC} \nonumber\\
  & + \left(-2\Theta^F{}_{AC} + \frac Vr\,\Sigma^F{}_{AC}\right)Y_{BF}
  - 2U^E\left(\mathcal R^F{}_{BEA}Y_{FC} + \mathcal R^F{}_{CEA}Y_{BF}\right).
  \label{eq:commXi2}
\end{align}
\end{widetext}
\emph{Proof.} The three pieces of \eqref{eq:Xi} can be commuted separately. The time derivative $2\partial_u$ contributes $-2\Theta$, in the same way that $\partial_r$ contributes $-\Sigma$ in \eqref{eq:commr}. In the radial term, differentiation of $-V/r$ gives $D_A(V/r)\,\partial_r$, and commuting $\partial_r$ gives $(V/r)\Sigma$. The angular term contributes $-2(D_AU^C)D_C$ from differentiating the shift and $2U^C[D_C,D_A]$ from commuting the angular derivatives. The latter is the curvature term. $\square$

\subsubsection{Derivative terms in the commutators}

In \eqref{eq:commXi0}--\eqref{eq:commXi2}, the terms containing $\Theta$, $\Sigma$ and the curvature multiply undifferentiated fields. They are therefore lower order in the reduced system.

The term $D_A(V/r)\,\partial_r(\cdot)$ contains the radial derivative of the transported field. For a field transported by $\Xi$, the radial derivative is independent of the derivative specified by its own equation. In Gundlach's reduction it is outside the set of evolved variables. The term $-2(D_AU^C)D_CY_{BD}$ requires the full angular gradient. At a point on a two-dimensional cut, $D_CY_{BD}$ has four independent components when $Y_{BD}$ is symmetric and trace-free. The divergence $D^BY_{BD}$ gives only two combinations. The contraction with $D_AU^C$ can involve the other two components, so the divergence alone does not determine this term.
Both obstructions vanish when $D_A(V/r) = 0$ and $D_AU^C = 0$, in particular about the Schwarzschild solution
(where also $\sigma_{AB} = 0$). This is why Gundlach's reduction~\cite{Gundlach2024} closes about Schwarzschild, and why
it does not close about a generic background. The first obstruction is removed by adding $R_{AB}=\partial_rP_{\langle AB\rangle}$ as a variable, together with a right-moving partner (Sec.~\ref{sec:level2}). The second is removed by taking the full angular
gradients, rather than divergence and curl, as the curvature-level variables.

\subsection{The metric and its first derivatives}
\label{sec:reduction}

The radial equations and the equation along $\Xi$ are coupled through angular derivatives. We arrange the coupling so that angular derivatives pass only between these two families of fields. A typical example is the pair formed by $P$ and the angular gradient $K$ of $\tilde h$. The equation for $K$ contains the full angular gradient of $P$, while the equation for $P$ contains the divergence of $K$. The gradient and divergence are adjoint up to sign, which is the starting point for the symmetriser.

The choice of which derivatives to retain is easiest to see in the radial equations. We keep $D_CP_{AB}$ as a derivative of $P$ in the equations for $Q$, $T$ and $K$. This retains the coupling to the field transported along $\Xi$. In the radial equations for $\tilde V$ and $\Upsilon=D\tilde U$, angular derivatives of $Q$, $T$ and $K$ would couple one radial equation to another, so we introduce separate variables for those derivatives. In Sec.~\ref{sec:level2} we derive their equations and obtain analogous pairs for $\partial_rP$ and $DP$. Section~\ref{sec:constraints} shows why keeping $DP$ in the first pair is also needed for constraint propagation.

\subsubsection{Variables}

\paragraph{Level 0.} The perturbations $\tilde\beta$, $\tilde h_{AB}$ (two components, trace-free with respect to $h_{AB}$),
$\tilde U^A$ and $\tilde V$.

\paragraph{Level 1.}
\begin{align}
  P_{AB} &\equiv \partial_r\big(r\,\tilde h_{AB}\big), \label{eq:Pdef}\\
  Q_A &\equiv r^4e^{-2\beta}\left(h_{AB}\,\partial_r\tilde U^B + \tilde h_{AB}\,\partial_rU^B - 2\tilde\beta\, X_A\right)\notag\\
       &\quad -2r^2D_A\tilde\beta, \label{eq:Qdef}\\
  T_A &\equiv D_A\tilde\beta,\qquad
  K_{CAB} \equiv D_C\tilde h_{AB},\qquad
  \Upsilon^A{}_B \equiv D_B\tilde U^A . \label{eq:TKUdef}
\end{align}
Here $X_A=h_{AB}\partial_r U^B$. The field $P_{AB}$ is the radial derivative of the rescaled angular metric perturbation $r\tilde h_{AB}$. The combination $Q_A$ reduces to Gundlach's $Q_a$ on Schwarzschild. The fields $T$, $K$ and $\Upsilon$ are the full angular gradients of $\tilde\beta$, $\tilde h$ and $\tilde U$, respectively.

\paragraph{Remark (trace of $P$).} Differentiating $h^{AB}\tilde h_{AB} = 0$ in $r$ gives
\begin{equation}
  h^{AB}P_{AB} = r\,\sigma^{AB}\tilde h_{AB}.
  \label{eq:trP}
\end{equation}
Thus $P_{AB}$ is trace-free only on a shear-free background. Its trace is an algebraic function of level-0 variables,
and only $P_{\langle AB\rangle}$ is an independent variable. We use $P$ without indices for these two independent components in the principal part and in the energy. In exact identities $P_{AB}$ includes its trace.

\subsubsection{Radial equations}

Each of the following is an identity in which the corresponding linearised field equation appears explicitly; on solutions
the last term vanishes.

\paragraph{Shear.} Directly from \eqref{eq:Pdef},
\begin{equation}
  \partial_r\tilde h_{AB} = \frac1r\left(P_{AB} - \tilde h_{AB}\right).
  \label{eq:rh}
\end{equation}

\paragraph{Lapse.} From \eqref{eq:lbeta} and \eqref{eq:rh},
\begin{equation}
  \partial_r\tilde\beta = \frac18\,\sigma^{AB}\left(P_{AB} - \tilde h_{AB}\right) + \frac r4\,\delta E_{rr}.
  \label{eq:rbeta}
\end{equation}

\paragraph{Shift.} Equation \eqref{eq:Qdef} is solved for the radial derivative of the shift:
\begin{equation}
  \begin{aligned}
  \partial_r\tilde U^A = h^{AB}\bigg[&\frac{e^{2\beta}}{r^4}\left(Q_B+2r^2T_B\right)\\
  &-\tilde h_{BC}\,\partial_rU^C+2\tilde\beta\,X_B\bigg].
  \end{aligned}
  \label{eq:rU}
\end{equation}

\paragraph{The $Q$-equation.} Insert \eqref{eq:Qdef} into the linearised $U$-equation \eqref{eq:lU}. The two $\tilde\beta$-derivative
terms combine as
$2r^4\partial_r(r^{-2}T_A) - \partial_r(2r^2T_A) = -8rT_A$, giving

\begin{align}
  \partial_r Q_A={}&-8r\,T_A-r\,h^{BC}\left(D_CP_{AB}-K_{CAB}\right)\notag\\
   &+r^2\Big(\tilde h^{BC}D_C\sigma_{AB}+\tfrac12\,\sigma^{BC}K_{ABC}\notag\\
   &\qquad+\sigma_{AB}\,h^{BE}h^{CF}K_{CEF}\Big)+2r^2\,\delta E_{rA}.
  \label{eq:rQ}
\end{align}
We used $D^B\partial_r\tilde h_{AB} = r^{-1}D^B(P_{AB} - \tilde h_{AB})$ (since $r$ is constant on $\mathcal S$) and
$D_C\tilde h^{BC} = h^{BE}h^{CF}K_{CEF}$. The only derivative of an evolved variable in \eqref{eq:rQ} is the divergence of $P$.
We retain this derivative in the radial equation for $Q$, as in Gundlach's reduction. Replacing its trace-free contribution by the
corresponding contraction of the level-2 variable $\mathcal P$ would be equally consistent with the field equations, but it spoils constraint
propagation (Sec.~\ref{sec:constraints}).

\paragraph{Angular gradients.} Since $[\partial_r, D_A]$ is algebraic, \eqref{eq:commr}, the radial equations of the
level-1 gradients follow by differentiating \eqref{eq:rh}--\eqref{eq:rU}:

\begin{align}
  \partial_r T_A
   &=D_A\partial_r\tilde\beta\notag\\
   &=\tfrac18\left(D_A\sigma^{BC}\right)\left(P_{BC}-\tilde h_{BC}\right)
      \notag\\
   &\quad+\tfrac18\,\sigma^{BC}\left(D_AP_{BC}-K_{ABC}\right)+\tfrac r4\,D_A\delta E_{rr}, \label{eq:rT}\\
  \partial_r K_{CAB}
   &=\frac1r\left(D_CP_{AB}-K_{CAB}\right)\notag\\
   &\quad-\Sigma^E{}_{CA}\,\tilde h_{EB}-\Sigma^E{}_{CB}\,\tilde h_{AE},
   \label{eq:rK}\\
  \partial_r\Upsilon^A{}_B
   &=D_B\big(\partial_r\tilde U^A\big)+\Sigma^A{}_{BC}\,\tilde U^C.
   \label{eq:rUps}
\end{align}
In \eqref{eq:rUps}, $D_B$ acting on the right-hand side of \eqref{eq:rU} produces $D_BQ_C$, $D_BT_C$, $K$, $\Upsilon$, $T$ and
background terms. Here $D_BQ_C$ and $D_BT_C$ are \emph{second} derivatives of the metric, and we replace them by the level-2
variables $\mathcal Q_{BC}$, $\mathcal T_{BC}$ of Sec.~\ref{sec:level2}. All terms of \eqref{eq:rUps} are then algebraic in the
variables. (Keeping them as true derivatives would couple two right-movers, which destroys hyperbolicity.)
In \eqref{eq:rT} and \eqref{eq:rK} the derivative $D_AP_{BC}$ is a true derivative, as in \eqref{eq:rQ}. We write
$D_CP_{AB} = D_CP_{\langle AB\rangle} + \tfrac12h_{AB}D_C(r\sigma^{EF}\tilde h_{EF})$, by \eqref{eq:trP}; the last term is algebraic. For an independent $K_{CAB}$ we evolve the trace-free part of \eqref{eq:rK}. The trace of its radial derivative follows from $h^{AB}K_{CAB}=0$.

\paragraph{The $V$-equation.} Equation \eqref{eq:lV} gives $\partial_r\tilde V$. Its angular derivatives include $D^AD^B\tilde h_{AB}=h^{AC}h^{BD}D_AK_{BCD}$ and $D^2\tilde\beta=h^{AB}D_AT_B$. The term $D_A\partial_r(r^4\tilde U^A)$ involves $D_AQ_B$ and $D_AT_B$ after using \eqref{eq:rU}. We introduce the corresponding second derivatives as fields in Sec.~\ref{sec:level2}. The right-hand side of the radial equation for $\tilde V$ is then algebraic, as in Gundlach's reduction.

\subsubsection{The principal part of the \texorpdfstring{$P$}{P}-equation}

Write the trace-free evolution equation as $\tfrac r2(\Xi P)_{\langle AB\rangle}=\mathfrak F_{AB}$.
The two terms containing $D_AT_B$ cancel on symmetrisation. The radial equation for $\tilde V$ contributes algebraic terms once the second derivatives are expressed in the variables of Sec.~\ref{sec:level2}. The only angular derivative left in $\mathfrak F_{AB}$ is the symmetric trace-free gradient of $Q_A$, with coefficient $-e^{2\beta}/r^2$. Appendix~\ref{sec:linearisation} gives the full calculation in Eqs.~\eqref{eq:XiP}--\eqref{eq:F1}. Below, $\doteq$ denotes equality up to terms algebraic in the variables.

The radial equation for $Q_A$ contains the divergence of $P_{AB}$, while the equation for $K_{CAB}$ contains its full angular gradient. This suggests the combination
\begin{equation}
  \mathfrak q_A\equiv Q_A+r^2h^{BE}K_{BAE}.
  \label{eq:frakq}
\end{equation}
When the constraints hold, $\mathfrak q_A=Q_A+r^2D^E\tilde h_{AE}$.
By \eqref{eq:rQ} and \eqref{eq:rK} the $DP$-terms cancel:
$-r\,h^{BC}D_CP_{AB} + r^2h^{BE}\,\tfrac1r D_BP_{AE} = 0$. Hence
\begin{equation}
  \partial_r\mathfrak q_A \doteq 0 .
  \label{eq:rq}
\end{equation}
The radial equation for $\mathfrak q$ still has algebraic sources. The combination in \eqref{eq:frakq} removes the angular derivative of $P$. The same cancellation occurs for
\begin{equation}
  \hat T_A \equiv T_A - \frac r8\,\sigma^{BC}K_{ABC}
  \qquad\text{with}\qquad \partial_r\hat T_A \doteq 0,
  \label{eq:That}
\end{equation}
by \eqref{eq:rT} and \eqref{eq:rK}.

Substituting $Q_A = \mathfrak q_A - r^2h^{CE}K_{CAE}$ into \eqref{eq:F1} gives
\begin{equation}
  \begin{aligned}
  \mathfrak F_{AB}\doteq{}&e^{2\beta}\big[h^{CE}D_BK_{CAE}\big]_{\langle AB\rangle}\\
     &-\frac{e^{2\beta}}{r^2}\big[D_{(B}\mathfrak q_{A)}\big]_{\langle AB\rangle}+\mathfrak g_{AB},
  \end{aligned}
  \label{eq:F2}
\end{equation}
where $\mathfrak g_{AB}$ collects the algebraic terms in $\mathcal K$, $\mathcal Q$, $\tilde V$ and $\Upsilon$ from \eqref{eq:F1}.

\paperresult{Lemma}{res:laplacian}{ (two-dimensional Laplacian identity)} Let $M_{BCAE}$ be symmetric in $(B,C)$ and trace-free symmetric
in $(A,E)$. Then
\begin{equation}
  \big[h^{CE}M_{BCAE}\big]_{\langle AB\rangle} = \frac12\,h^{CE}M_{CEAB}.
  \label{eq:lemma1}
\end{equation}

\emph{Proof.} Both sides are linear in $M$. Symmetric tensors in $(B,C)$ are spanned by $k_Bk_C$, so it suffices to take
$M_{BCAE} = k_Bk_C\,\eta_{AE}$. The identity then reads $2\big[k_Bk^E\eta_{AE}\big]_{\langle AB\rangle} = |k|_h^2\eta_{AB}$. This is
\eqref{eq:2Did} with $Y_{AB}=k_Ak_B-\tfrac12h_{AB}|k|_h^2$ and $Z_{AB}=\eta_{AB}$: the right-hand side of \eqref{eq:2Did} is pure trace,
so the trace-free part of its left-hand side vanishes. $\square$

\paragraph{The Laplacian form.} Apply \eqref{eq:lemma1} to $M_{BCAE} = D_{(B}K_{C)AE}$. The antisymmetric part,
$D_{[B}K_{C]AE}$, is the \emph{curl of $K$}. On the constraint surface it equals the curvature term
$\tfrac12[D_B,D_C]\tilde h_{AE}$, which is algebraic in $\tilde h$. We define the evolution of $P$ by replacing the curl of $K$
by this value:
\begin{equation}
  \begin{aligned}
  \tfrac r2\,\big(\Xi P\big)_{\langle AB\rangle}\doteq{}&\frac{e^{2\beta}}2\,D^CK_{CAB}\\
     &-\frac{e^{2\beta}}{r^2}\big[D_{(B}\mathfrak q_{A)}\big]_{\langle AB\rangle}+\mathfrak g_{AB}
  \end{aligned}
  \label{eq:Pfinal}
\end{equation}
This differs from \eqref{eq:Ptransport} by $e^{2\beta}$ times the curl constraint
$Z^K_{BCAE}\equiv D_{[B}K_{C]AE} - \tfrac12[D_B,D_C]\tilde h_{AE}$, contracted with $h^{CE}$. On the constraint surface,
the first term is $\tfrac12e^{2\beta}D^CD_C\tilde h_{AB}$. The angular Laplacian of the metric perturbation drives $P$, just as $D^2\phi$ drives $\partial_r(r\phi)$ for a scalar wave.

\subsubsection{Summary of level 0 and level 1}

\begin{table*}[t]
\caption{Equations and derivative couplings at levels 0 and 1.}
\label{tab:first-level}
\begin{ruledtabular}
\begin{tabular}{lll}
  variable & equation & derivatives of variables \\
  $\tilde h_{AB}$, $\tilde\beta$, $\tilde U^A$ & \eqref{eq:rh}--\eqref{eq:rU}, $\partial_r$ & none \\
  $\tilde V$ & \eqref{eq:lV} with \eqref{eq:rVlev2}, $\partial_r$ & none (level-2 variables, algebraically) \\
  $\Upsilon^A{}_B$ & \eqref{eq:rUps}, $\partial_r$ & none (level-2 variables, algebraically) \\
  $K_{CAB}$ & \eqref{eq:rK}, $\partial_r$ & $\tfrac1r D_CP_{AB}$ \\
  $Q_A$ & \eqref{eq:rQ}, $\partial_r$ & $-r\,D^BP_{AB}$ \\
  $T_A$ & \eqref{eq:rT}, $\partial_r$ & $\tfrac18\sigma^{BC}D_AP_{BC}$ \\
  $P_{\langle AB\rangle}$ & \eqref{eq:Pfinal}, $\tfrac r2\Xi$ & $\tfrac{e^{2\beta}}2D^CK_{CAB}$, $-\tfrac{e^{2\beta}}{r^2}[D_{(B}\mathfrak q_{A)}]_{\langle AB\rangle}$ \\
\end{tabular}
\end{ruledtabular}
\end{table*}
Table~\ref{tab:first-level} summarises the level-1 block. $K$ is the partner of $P$. It sees the whole gradient of $P$, and $P$ sees it through its
divergence. The combinations $\mathfrak q$ and $\hat T$ see no derivative of $P$. Level 2 (Sec.~\ref{sec:level2}) supplies the
variables $\mathcal K$, $\mathcal Q$, $\mathcal T$ needed by the $V$- and $\Upsilon$-equations, together with the remaining two
blocks.

\subsection{Second derivatives and the radial pair}
\label{sec:level2}

The radial equations for $\tilde V$ and $\Upsilon$ already use variables for derivatives of $Q$, $T$ and $K$. To obtain their own radial equations, we differentiate the equations for $Q$, $T$ and $K$ on the cuts. This introduces angular derivatives of $\mathcal P$, the gradient of the trace-free part of $P_{AB}$. The commutators in its equation also involve the radial derivative $R$ of that part, so we need an evolution equation for $R$. Its partner is $S=\partial_rK$, which enters because the equation for $P$ contains the divergence of $K$.

The reason to give $R$ its own partner can be seen by differentiating the principal part of the $P$ equation. A radial derivative of $D^CK_{CAB}$ gives $D^CS_{CAB}$, up to terms already accounted for by the commutators. The radial equation of $S$ in turn contains $D_CR_{AB}/r$. This forms a closed pair at the level of derivatives, even though both equations contain undifferentiated fields from the rest of the system.

\subsubsection{Variables}

\paragraph{Radial pair.}
\begin{equation}
  R_{AB} \equiv \partial_r P_{\langle AB\rangle},\qquad S_{CAB} \equiv \partial_r K_{CAB}.
  \label{eq:RSdef}
\end{equation}
$R$ is transported along $\Xi$; $S$ obeys an equation in $r$. Their traces are algebraic: differentiating
$h^{AB}P_{\langle AB\rangle} = 0$ and $h^{AB}K_{CAB} = 0$ in $r$ gives
\[
  h^{AB}R_{AB} = \sigma^{AB}P_{\langle AB\rangle},\qquad h^{AB}S_{CAB} = \sigma^{AB}K_{CAB}.
\]
Only the trace-free parts of $R$ and $S$ are independent; their traces are fixed by these relations throughout.

\paragraph{Level 2.}
\begin{equation}
  \begin{aligned}
  \mathcal P_{CAB}&\equiv D_CP_{\langle AB\rangle},&
  \mathcal Q_{CA}&\equiv D_CQ_A,\\
  \mathcal T_{CA}&\equiv D_CT_A,&
  \mathcal K_{DCAB}&\equiv D_DK_{CAB}.
  \end{aligned}
  \label{eq:lev2def}
\end{equation}
$\mathcal P$ and $\mathcal K$ are trace-free symmetric in their last two indices, because $D_C h_{AB} = 0$. In parallel
with \eqref{eq:frakq} and \eqref{eq:That} we use the combinations
\begin{equation}
  \begin{aligned}
  \mathfrak Q_{CA}&\equiv \mathcal Q_{CA}+r^2\,h^{BE}\mathcal K_{CBAE},\\
  \mathfrak T_{CA}&\equiv \mathcal T_{CA}-\frac r8\,\sigma^{BE}\mathcal K_{CABE}.
  \end{aligned}
  \label{eq:frakQT}
\end{equation}
When the constraints hold, $\mathfrak Q_{CA} = D_C\mathfrak q_A$ exactly, while
$\mathfrak T_{CA} = D_C\hat T_A + \tfrac r8\,(D_C\sigma^{BE})K_{ABE}$, which differs from $D_C\hat T_A$ by an algebraic term. We do not introduce second derivatives of the shift.

\paragraph{Notation.} Here and below $\doteq$ omits algebraic terms unless retained explicitly.

\subsubsection{How a derived equation inherits its principal part}

Let $X$ be a level-1 variable with equation $\mathcal O X = F$, where $\mathcal O\in\{\partial_r, \tfrac r2\Xi\}$. The
equation of $D_CX$ (or of $\partial_rX$) is obtained by applying $D_C$ (or $\partial_r$) to it. Equations~\eqref{eq:commr} and \eqref{eq:commXi2} leave two derivative terms from the commutators,
\[
  \begin{aligned}
  &\tfrac r2D_C(V/r)\,\partial_rP_{\langle AB\rangle}-r(D_CU^E)D_EP_{\langle AB\rangle}\\
  &\quad=\tfrac r2D_C(V/r)R_{AB}-r(D_CU^E)\mathcal P_{EAB}.
  \end{aligned}
\]
When the new derivative falls on an undifferentiated metric field or first-derivative variable in $F$, we replace the result by the corresponding variable. When it falls on a derivative of a level-1 variable, we write the resulting second derivative as the derivative of a level-2 variable. For example, $D_DD_CP_{\langle AB\rangle}$ becomes $D_D\mathcal P_{CAB}$. Derivatives of the level-2 variables, $\tilde V$ and $\Upsilon$ in $F$ are retained as derivatives.
Every principal term of a derived equation is therefore visible in $F$, with the derivative carried through.

\subsubsection{Right-movers at level 2}

Applying $D_C$ to \eqref{eq:rQ}, \eqref{eq:rT} and \eqref{eq:rK}:
\begin{align}
  \partial_r\mathcal Q_{CA} &\doteq -r\,h^{BE}D_C\mathcal P_{EAB}, \label{eq:rcQ}\\
  \partial_r\mathcal T_{CA} &\doteq \tfrac18\,\sigma^{BE}D_C\mathcal P_{ABE}, \label{eq:rcT}\\
  \partial_r\mathcal K_{DCAB} &\doteq \frac1r\,D_D\mathcal P_{CAB}. \label{eq:rcK}
\end{align}
$\mathcal K$ sees the whole gradient of $\mathcal P$. The combinations \eqref{eq:frakQT} see none of it:
\begin{equation}
  \partial_r\mathfrak Q_{CA} \doteq 0,\qquad \partial_r\mathfrak T_{CA} \doteq 0,
  \label{eq:rfrak}
\end{equation}
since $-r\,h^{BE}D_C\mathcal P_{EAB} + r^2h^{BE}\,\tfrac1rD_C\mathcal P_{BAE} = 0$, and similarly for $\mathfrak T$.

\subsubsection{The \texorpdfstring{$\mathcal P$}{P}-equation}

Apply $D_D$ to \eqref{eq:Pfinal}. In the first term,
$D_DD^CK_{CAB} = h^{CE}D_DD_CK_{EAB} \to h^{CE}D_D\mathcal K_{CEAB}$. In the second, $D_DD_B\mathfrak q_A\to D_D\mathfrak Q_{BA}$.
In $D_D\mathfrak g$ the level-2 variables, $\tilde V$ and $\Upsilon$ keep their derivatives. The shear term of $\mathfrak g$ is
\emph{identically} a function of $\mathfrak Q$:
\[
  \frac{re^{2\beta}}4\,\sigma_{AB}\Big(\mathcal K^{CD}{}_{CD} + \frac1{r^2}\mathcal Q^C{}_C\Big) = \frac{e^{2\beta}}{4r}\,\sigma_{AB}\,\mathfrak Q^C{}_C ,
\]
because $h^{CA}h^{BE}\mathcal K_{CBAE} = \mathcal K^{CD}{}_{CD}$. So $\mathfrak g$ contains $\mathfrak Q$, $\tilde V$, $\Upsilon$ and level-0/1
variables, but not $\mathcal K$ or $\mathcal Q$ separately. The result is
\begin{equation}
  \begin{aligned}
  \tfrac r2\,\Xi\mathcal P_{DAB}\doteq{}&\frac{e^{2\beta}}2\,h^{CE}D_D\mathcal K_{CEAB}\\
     &-\frac{e^{2\beta}}{r^2}\,D_D\big[\mathfrak Q_{(BA)}\big]_{\langle AB\rangle}+D_D\mathfrak g_{AB}.
  \end{aligned}
  \label{eq:XicPnat}
\end{equation}
In the first term the derivative index $D$ sits outside, while $\mathcal K$ is contracted with itself. The partner equation
\eqref{eq:rcK}, however, puts the derivative index of $\mathcal P$ on the \emph{first} slot of $\mathcal K$. We move it there
using the reduction constraints.

\paperresult{Lemma}{res:slots}{ (exchange of derivative and slot)} When the constraints hold,
\begin{equation}
  h^{CE}D_D\mathcal K_{CEAB} = h^{CE}D_E\mathcal K_{CDAB} + (\text{algebraic in } K, \tilde h).
  \label{eq:lemma2}
\end{equation}
More precisely, with $C^{\mathcal K}_{DCAB} \equiv \mathcal K_{DCAB} - D_DK_{CAB}$ and the curl constraint $Z^K$ of \eqref{eq:Pfinal},
\begin{multline}
  h^{CE}\big(D_E\mathcal K_{CDAB}-D_D\mathcal K_{CEAB}\big)\\
  =h^{CE}\big(D_EC^{\mathcal K}_{CDAB}-D_DC^{\mathcal K}_{CEAB}\big)\\
  {}+2h^{CE}D_CZ^K_{EDAB}+(\text{algebraic}).
  \label{eq:lemma2b}
\end{multline}

\emph{Proof.} Insert $\mathcal K=C^{\mathcal K}+DK$. The remainder is
$h^{CE}(D_ED_CK_D - D_DD_CK_E)$. Commuting $D_E$ and $D_D$ past $D_C$ costs curvature terms (algebraic in $K$), and leaves
$h^{CE}D_C(D_EK_D - D_DK_E) = 2h^{CE}D_CD_{[E}K_{D]}$. Finally $D_{[E}K_{D]} = Z^K_{ED} + \tfrac12[D_E,D_D]\tilde h$, where the
last term is algebraic. $\square$

We define the $\mathcal P$-equation with the right-hand side of \eqref{eq:lemma2}:
\begin{equation}
  \begin{aligned}
  \tfrac r2\,\Xi\mathcal P_{DAB}\doteq{}&\frac{e^{2\beta}}2\,D^C\mathcal K_{CDAB}\\
     &-\frac{e^{2\beta}}{r^2}\,D_D\big[\mathfrak Q_{(BA)}\big]_{\langle AB\rangle}+D_D\mathfrak g_{AB}
  \end{aligned}
  \label{eq:XicPfinal}
\end{equation}
The first term now contracts the derivative with the index of $\mathcal K$ supplied by \eqref{eq:rcK}. When the constraints hold it is $\tfrac12 e^{2\beta}D^2(D_D\tilde h_{AB})$, the angular Laplacian of the gradient of the metric perturbation.

\subsubsection{The radial pair}

\paragraph{$R$.} By $[\Xi,\partial_r] = \partial_r(V/r)\partial_r - 2(\partial_rU^C)D_C + (\text{algebraic})$, the $R$-equation is
$r\partial_r\big[r^{-1}\cdot\eqref{eq:Pfinal}\big]$: the $r$-derivative of \eqref{eq:Pfinal} minus $r^{-1}$ times \eqref{eq:Pfinal}. The
subtraction removes the term $\tfrac12\Xi P$ that $\partial_r$ produces from the factor $\tfrac r2$, which contains $\partial_uP$. In $r^{-1}\cdot\eqref{eq:Pfinal}$ the derivatives $D^CK$ and $D\mathfrak q$ are replaced by $\mathcal K$ and $\mathfrak Q$.
When the radial derivative falls on $D^CK_{CAB}$, the resulting derivative term is $D^CS_{CAB}$. By \eqref{eq:rq}, $\partial_r\mathfrak q$ is algebraic in level-1 variables. Hence $D_B\partial_r\mathfrak q_A$ is algebraic after replacing their angular gradients by level-2 variables. The radial derivatives of $\tilde V$ and $\Upsilon$ in $\mathfrak g$ are given by \eqref{eq:rVlev2} and \eqref{eq:rUps}. For the shear combination, the derivative terms cancel by \eqref{eq:rcQ} and \eqref{eq:rcK},
\begin{widetext}
\[
  \partial_r\Big(\mathcal K^{CD}{}_{CD}+\tfrac1{r^2}\mathcal Q^C{}_C\Big)
  \doteq\tfrac1r\big(h^{DA}h^{CB}D_D\mathcal P_{CAB}
                   -h^{CA}h^{BE}D_C\mathcal P_{EAB}\big)=0 .
\]
\end{widetext}
Where $\partial_r$ falls on an undifferentiated $K$, \eqref{eq:rK} produces $D_CP_{AB}$. We use $\mathcal P_{CAB}$ for the derivative of the trace-free part and reconstruct the derivative of the trace using \eqref{eq:trP}. This keeps the angular derivative of $P$ out of the $R$-equation. Thus
\begin{equation}
  \tfrac r2\,\Xi R_{AB} \doteq \frac{e^{2\beta}}2\,D^CS_{CAB}.
  \label{eq:XiR}
\end{equation}

\paragraph{$S$.} The $r$-derivative of \eqref{eq:rK}, with $\partial_rD_CP_{AB}\doteq D_CR_{AB}$, $\partial_rK = S$ and
$D_CP\to\mathcal P$ in the algebraic terms, is
\begin{equation}
  \partial_r S_{CAB} \doteq \frac1r\,D_CR_{AB}.
  \label{eq:rS}
\end{equation}
The pair $(R,S)$ is a copy of the level-1 pair $(P,K)$, one radial derivative up.

\subsubsection{Summary of the principal part}

\begin{table*}[t]
\caption{Derivative couplings in the three blocks of the principal part.}
\label{tab:principal-part}
\begin{ruledtabular}
\begin{tabular}{llll}
  block & left-mover ($\tfrac r2\Xi$) & universal partner ($\partial_r$) & other right-movers seen \\
  level 1 & $P$: $\tfrac{e^{2\beta}}2D^CK_{CAB}$ & $K$: $\tfrac1rD_CP_{AB}$ & $\mathfrak q$ \\
  radial & $R$: $\tfrac{e^{2\beta}}2D^CS_{CAB}$ & $S$: $\tfrac1rD_CR_{AB}$ & none \\
  level 2 & $\mathcal P$: $\tfrac{e^{2\beta}}2D^C\mathcal K_{CDAB}$ & $\mathcal K$: $\tfrac1rD_D\mathcal P_{CAB}$ & $\mathfrak Q$, $\tilde V$, $\Upsilon$ \\
\end{tabular}
\end{ruledtabular}
\end{table*}
Table~\ref{tab:principal-part} gives the derivative couplings in the three blocks. The radial equations for $\mathfrak q$, $\hat T$, $\mathfrak Q$, $\mathfrak T$, $\tilde V$, $\Upsilon$ and the metric variables contain no angular derivative of a field transported along $\Xi$. The equations for $Q$, $T$, $\mathcal Q$ and $\mathcal T$ contain such derivatives, and the transported equations use these variables only through the combinations above. Subtracting a multiple of the corresponding partner gives the combinations with radial equations free of these derivative terms. The angular derivatives couple the two families within each block. The advection in $\Xi$ acts within the transported family.

\section{Symmetric hyperbolicity}
\label{sec:symmetric}

The first-order system now has three groups of equations with the same pattern of angular derivatives. We construct the symmetriser once for this pattern and then apply it to the three groups. The construction is pointwise in spacetime. The symmetriser may vary with the background, but at a given point it must work for every angular wave covector. This property allows us to return from the principal symbol to an energy identity for fields with variable coefficients.

\subsection{The principal symbol and the symmetry condition}

Write $\mathbf w=(p,w)$, where $p=(P,R,\mathcal P)$ contains the fields transported by $\tfrac r2\Xi$ and $w$ contains the fields obeying radial equations. Each group contains only the independent components.
By the summary of Sec.~\ref{sec:level2},
\begin{equation}
  \tfrac r2\,\Xi\, p = \mathcal A^C\,D_C w + \ldots,\qquad
  \partial_r w = \mathcal B^C\,D_C p + \ldots,
  \label{eq:system}
\end{equation}
where the dots are algebraic. In coordinates $(u,r,x^A)$ the system reads $\sum_\mu\mathbf C^\mu\partial_\mu\mathbf w = \ldots$, with
\begin{equation}
  \begin{gathered}
  \mathbf C^u=\begin{pmatrix}r\,I&0\\0&0\end{pmatrix},\quad
  \mathbf C^r=\begin{pmatrix}-\tfrac V2\,I&0\\0&I\end{pmatrix},\\[3pt]
  \mathbf C^A=\begin{pmatrix}rU^A\,I&-\mathcal A^A\\-\mathcal B^A&0\end{pmatrix}.
  \end{gathered}
  \label{eq:Cmu}
\end{equation}
Each $I$ denotes the identity on the corresponding block.
We write $\mathcal A(k) = \mathcal A^Ck_C$ and $\mathcal B(k) = \mathcal B^Ck_C$. Transposes and tensor norms use the inner products induced by $h_{AB}$.

The system is \emph{symmetric hyperbolic} if there is a smooth positive definite $\mathbf H$, independent of $k$, for which all $\mathbf H\mathbf C^\mu$ are symmetric and $\mathbf H\mathbf C^\mu\partial_\mu t$ is positive for some function $t$.

Symmetry of $\mathbf H\mathbf C^u$ forces $\mathbf H_{wp} = 0$, so $\mathbf H = \operatorname{blockdiag}(H_p, H_w)$. The remaining
condition is
\begin{equation}
  H_w\,\mathcal B(k) = \mathcal A(k)^{\!\top} H_p\qquad\text{for all } k.
  \label{eq:symcond}
\end{equation}
For $t = u + r/\lambda$ we get
$\mathbf H\mathbf C^\mu\partial_\mu t = \operatorname{blockdiag}\big[(r - V/2\lambda)H_p,\ H_w/\lambda\big]$, which is positive for any
$\lambda > \max(0, V/2r)$. In particular, where $V<0$ every $\lambda>0$ is admissible. (With $\ell=\partial_r$, the cuts have
$\theta_\ell=2/r>0$ and $\theta_n=-V/r^2+D_AU^A$. So they are never future trapped in these coordinates, and in spherical symmetry
$V<0$ is the anti-trapped sign pattern. An example is the white-hole region of Schwarzschild in outgoing coordinates.)

\paragraph{A necessary condition, and why the field equations need help.} If $\mathcal A(k)\mathcal B(k)v = 0$, then
\eqref{eq:symcond} gives
\[
  |H_w^{1/2}\mathcal B v|^2 = v^\top H_p\mathcal A\mathcal B v = 0,
\]
so $\mathcal Bv = 0$. Consider the level-2 block with the field equations' own representative \eqref{eq:XicPnat}, and take
the ``curl-type'' modes $\mathcal P_{DAB}=\epsilon_D{}^E k_E\eta_{AB}$. For such a mode $v$, the coupling $h^{CE}k_D\mathcal K_{CE\cdot\cdot}$ annihilates $\mathcal Bv=\tfrac1r k\otimes v$. Hence $\mathcal A\mathcal Bv=0$ even though $\mathcal Bv\ne0$.
For a genuine gradient $\mathcal P_{DAB}=D_DP_{\langle AB\rangle}$, the curl equals $\tfrac12[D_E,D_D]P_{\langle AB\rangle}$. This curvature term is algebraic, so the frozen principal symbol obeys $k_{[E}\mathcal P_{D]AB}=0$. The modes above violate this relation. Lemma~\ref{res:slots} changes the equation to control them. Lemma~\ref{res:laplacian} plays the same role at level 1.

\subsection{The algebraic lemma}

The simplest case is a pair consisting of $p$ and a field whose radial equation contains the angular gradient of $p$. The opposite coupling in the $p$ equation is through a divergence. Some of our equations for $p$ also contain derivatives of other radial fields. The lemma below incorporates these extra terms by allowing the energy of the radial fields to contain cross terms. A positive weight on the remaining fields gives a positive radial energy.

Call a right-mover $y$ a \emph{universal partner} of a left-mover $p$ if $\mathcal B_y(k)p = \tfrac1r\,k\otimes p$, i.e.
$\partial_r y_{C\cdots} \doteq \tfrac1r D_Cp_{\cdots}$. Then $\mathcal B_y(k)$ is injective for $k_A\ne0$, and every bilinear expression in
$(k,p)$ is a constant linear image of $k\otimes p$.

\paperresult{Lemma}{res:block}{} Consider a block with left-mover $p$, universal partner $y$, and further right-movers $x_1,\ldots,x_m$.
Suppose
\begin{enumerate}
  \item[(i)] $\mathcal B_{x_i} = 0$ for all $i$;
  \item[(ii)] $\mathcal A_y(k)=c_0\,\mathcal B_y(k)^\top$ with $c_0>0$. The equation for $p$ contains $\tfrac{c_0}{r}D^Cy_{C\cdots}$.
  \item[(iii)] $\mathcal A_{x_i}(k)$ is any linear function of $k$ with constant coefficients.
\end{enumerate}
Then there are maps $L_i$ with $L_i\mathcal B_y(k)=\mathcal A_{x_i}(k)^\top$. To obtain a weight that depends smoothly on the coefficients, take $\eta=1+c_0^{-1}\sum_i\operatorname{tr}(L_i^\top L_i)$. This gives $\eta>\sum_i\|L_i\|^2/c_0$, so
\begin{equation}
  H_p = I,\qquad
  H_w = \begin{pmatrix} c_0\,I & L_1^\top & \cdots & L_m^\top\\ L_1 & \eta\,I & & \\ \vdots & & \ddots & \\ L_m & & & \eta\,I\end{pmatrix}
  \label{eq:Hw}
\end{equation}
is positive definite and satisfies \eqref{eq:symcond}. Moreover $\mathcal A(k)\mathcal B(k) = \tfrac{c_0}{r^2}|k|_h^2\,I$.

\emph{Proof.} Since $\mathcal A_{x_i}(k)^\top p$ is bilinear in $(k,p)$, it equals $L_i(k\otimes p)/r$ for a constant map $L_i$. By (i), $H_w\mathcal B(k)=(c_0\mathcal B_y,L_1\mathcal B_y,\ldots)$. This equals $(\mathcal A_y^\top,\mathcal A_{x_1}^\top,\ldots)$ by (ii) and the definition of $L_i$. The Schur complement of the $\eta$-block is $c_0-\eta^{-1}\sum_iL_i^\top L_i>0$. Finally, $\mathcal A\mathcal B=c_0\mathcal B_y^\top\mathcal B_y=\tfrac{c_0}{r^2}|k|_h^2 I$. $\square$

\paragraph{Remark.} If some right-mover $x$ has $\mathcal B_x\neq0$ but $\mathcal A_x = 0$, then by universality
$\mathcal B_x = N\mathcal B_y$ for a constant $N$. The combination $x - Ny$ satisfies (i), and $\mathcal A_y$ is unchanged. This is
exactly the passage $T\to\hat T$, $\mathcal T\to\mathfrak T$, $Q\to\mathfrak q$, $\mathcal Q\to\mathfrak Q$. For $\mathfrak q$ and
$\mathfrak Q$ it has already been built into the equations.

\subsection{The theorem}

By Secs.~\ref{sec:reduction} and \ref{sec:level2} the system decomposes into three blocks. Each satisfies Lemma~\ref{res:block} with
$c_0 = \tfrac r2e^{2\beta}$:
\begin{center}
\begin{tabular}{llll}
  block & $p$ & $y$ & $x_i$ with $\mathcal A_{x_i}\ne0$ \\ \hline
  level 1 & $P$ & $K$ & $\mathfrak q$ \\
  radial & $R$ & $S$ & --- \\
  level 2 & $\mathcal P$ & $\mathcal K$ & $\mathfrak Q$, $\tilde V$, $\Upsilon$ \\
\end{tabular}
\end{center}
Equations \eqref{eq:Pfinal}, \eqref{eq:XiR} and \eqref{eq:XicPfinal}, paired with \eqref{eq:rK}, \eqref{eq:rS} and \eqref{eq:rcK}, give condition (ii). Equations \eqref{eq:rq}, \eqref{eq:That} and \eqref{eq:rfrak} give condition (i) after the changes of variables described above. The remaining radial fields have no angular coupling. Each partner belongs to a single block, so the symmetriser can be assembled block by block.

\paperresult{Theorem}{res:linear}{} Let $(h_{AB},\beta,U^A,V)$ be a smooth solution of the vacuum Einstein equations with cosmological constant
$\Lambda$ in Bondi gauge, with $r>0$. The first-order reduction evolves the metric perturbations $\tilde\beta,\tilde h,\tilde U,\tilde V$ together with $P,Q,T,K,\Upsilon$, $R,S$, and $\mathcal P,\mathcal Q,\mathcal T,\mathcal K$. Its equations are \eqref{eq:rh}--\eqref{eq:rUps}, \eqref{eq:rVlev2}, \eqref{eq:Pfinal}, \eqref{eq:rcQ}--\eqref{eq:rcK}, \eqref{eq:XicPfinal}, \eqref{eq:XiR} and \eqref{eq:rS}.
It is symmetric hyperbolic, with $\mathbf H = \operatorname{blockdiag}(I_p, H_w)$ and $H_w$ assembled from \eqref{eq:Hw}
block by block (in the basis $\mathfrak q,\hat T,\mathfrak Q,\mathfrak T$). In the coordinates $(u,r,x^A)$, the characteristic covectors $\xi=(\omega,\rho,k_A)\ne0$ satisfy $\rho=0$ or the null condition
\begin{equation}
  \begin{gathered}
  \rho\left[2(\omega+U^Ak_A)-\frac Vr\,\rho\right]
     =\kappa\equiv\frac{e^{2\beta}}{r^2}\,h^{AB}k_Ak_B\\
  \Longleftrightarrow\quad g^{\mu\nu}\xi_\mu\xi_\nu=0.
  \end{gathered}
  \label{eq:charcone}
\end{equation}
Indeed, with $\xi(\Xi)\equiv2(\omega+U^Ak_A)-V\rho/r$,
$N_p$ left-moving and $N_w$ right-moving components, and $\mathcal A(k)\mathcal B(k) = \frac{e^{2\beta}}{2r}|k|_h^2\,I$ (Lemma~\ref{res:block}),
\[
  \det\Big(\sum_\mu\mathbf C^\mu\xi_\mu\Big)\ \propto\ \rho^{\,N_w-N_p}\Big[\tfrac r2\,\rho\,\xi(\Xi)-\tfrac{e^{2\beta}}{2r}|k|_h^2\Big]^{N_p}.
\]
There is no separate branch $\xi(\Xi)=0$ for $k\neq0$. For $k=0$ it is contained in the null-cone factor.

\emph{Proof.} The symmetriser follows from Lemma~\ref{res:block}. For $\rho\ne0$, insert a plane wave with phase $\omega u + \rho r + k_Ax^A$ into \eqref{eq:system}. This gives
$w = \rho^{-1}\mathcal B(k)p$ and
$\tfrac r2\big[2(\omega+U\!\cdot k) - V\rho/r\big]p = \rho^{-1}\mathcal A\mathcal Bp = \rho^{-1}\tfrac r2\kappa\,p$. Finally,
$g^{\mu\nu}\xi_\mu\xi_\nu = -e^{-2\beta}\rho\big[2(\omega+U\!\cdot k) - V\rho/r\big] + h^{AB}k_Ak_B/r^2$. $\square$

\paragraph{Consequences of the symmetriser.}
The sign of $\mathcal A\mathcal B$ is fixed by \eqref{eq:charcone}, so the positivity of $c_0$ in all three blocks checks the signs in Secs.~\ref{sec:reduction}--\ref{sec:level2}. The matrix $\mathbf H$ depends smoothly on the background through $r$, $\beta$ and the maps $L_i$, whose coefficients include $\sigma_{AB}$ and $D_AU^B$. We can choose $\eta$ smoothly. The energy estimate on the slices $t=u+r/\lambda$ therefore applies across a horizon as well.

The energy is equivalent to the $L^2$ norm of the reduction variables. In the shear sector, $K$ and $\mathcal K$ give the angular derivatives, and $P$, $\mathcal P$, $R$ and $S$ supply the radial and mixed derivatives. Together they control every first and second derivative of $\tilde h$ in $(r,x^A)$. The energy also controls the full Hessian of $\tilde\beta$, as well as $D\tilde U$, $Q$ and $DQ$. On fields satisfying the constraints, the elliptic estimates on the cuts in Sec.~\ref{sec:consequences} recover most of this control from Gundlach's divergence and curl variables~\cite{Gundlach2024}. The additional quantity is $R$. Retaining full gradients allows the local reduction to be symmetric hyperbolic on independent states as well. The angular regularity in the gauge sector is weaker. In particular, $D\tilde V$ and $DD\tilde U$ lie outside both energy norms.

\section{Constraint propagation}
\label{sec:constraints}

The reduced system treats the new variables as independent fields. A solution therefore gives a metric perturbation only if, for example, the evolved field $K_{CAB}$ equals $D_C\tilde h_{AB}$. We define the difference between these two expressions as a reduction constraint. The same construction applies to each independent derivative variable.

The constraint equations can be read off without recomputing the Einstein tensor. One compares the equation for the independent field with the equation obtained by differentiating its parent equation. A replacement of a derivative by a new variable contributes the corresponding constraint. A replacement under a derivative contributes a derivative of that constraint. The calculation below shows that the differentiated constraints enter in pairs of the same form as in the main system. The constraint system is homogeneous, so a flux estimate with zero initial data and compatible boundary conditions makes all the differences vanish.

\subsection{The constraints}

The field $P$ carries no constraint, because \eqref{eq:rh} \emph{is} its definition. Equation \eqref{eq:rU} is the
definition of $Q$ with $D_A\tilde\beta$ replaced by $T_A$. Hence $Q_A$ differs from \eqref{eq:Qdef} evaluated on the level-0
fields by $-2r^2C^T_A$, an algebraic multiple of the constraint below. The remaining reduction variables define

\begin{align*}
  C^K_{CAB}&=K_{CAB}-D_C\tilde h_{AB},&
  C^T_A&=T_A-D_A\tilde\beta,\\
  C^\Upsilon{}^A{}_B&=\Upsilon^A{}_B-D_B\tilde U^A,\\
  C^R_{AB}&=R_{AB}-\partial_rP_{\langle AB\rangle},\\
  C^S_{CAB}&=S_{CAB}-\partial_r K_{CAB},\\
  C^{\mathcal P}_{CAB}&=\mathcal P_{CAB}-D_CP_{\langle AB\rangle},\\
  C^{\mathcal Q}_{CA}&=\mathcal Q_{CA}-D_CQ_A,&
  C^{\mathcal T}_{CA}&=\mathcal T_{CA}-D_CT_A,\\
  C^{\mathcal K}_{DCAB}&=\mathcal K_{DCAB}-D_DK_{CAB}.
\end{align*}
together with the combinations $C^{\mathfrak Q} = C^{\mathcal Q} + r^2h\,C^{\mathcal K}$ and $C^{\mathfrak T} = C^{\mathcal T} - \tfrac r8\sigma\,C^{\mathcal K}$
(contracted as in \eqref{eq:frakQT}). These equal $\mathfrak Q - D\mathfrak q$ and
$\mathfrak T_{CA} - D_C\hat T_A - \tfrac r8(D_C\sigma^{BE})K_{ABE}$; the last, algebraic term is the one of \eqref{eq:frakQT}. We also use the curl
constraint of $K$,
\[
  Z^K_{BCAE} = D_{[B}K_{C]AE} - \tfrac12[D_B,D_C]\tilde h_{AE} = D_{[B}C^K_{C]AE}.
\]
Below, $\overset{c}{=}$ denotes equality up to terms that are algebraic, with background coefficients, in the constraint
quantities just listed.

\subsection{The mechanism}

Let $Y$ be a reduction variable that stands for $\mathcal DX$, where $\mathcal D$ is $D_C$ or $\partial_r$. Write
$C^Y = Y - \mathcal DX$. The equation of $Y$ was obtained by applying $\mathcal D$ to the equation $\mathcal OX = F$ of $X$, with
three modifications. In (a), a derivative of a variable was replaced by the variable standing for it. In (b), a commutator term $\partial_r P$ or $DP$ was replaced by $R$ or $\mathcal P$. In (c), the equation was changed by a combination of constraints, as in Lemmas~\ref{res:laplacian} and~\ref{res:slots} and in the use of $DS$ for $R$.
On a solution of the reduced system, $\mathcal OC^Y$ is the difference between the equation of $Y$ and $\mathcal D$ applied to the
equation of $X$.
Modifications (a) and (b) give differences between a variable and its definition, which are algebraic in the constraints. Modification (c) contributes the constraint combination added to the equation.
Derivatives of constraints can therefore arise \emph{only} from (c), and from those true derivatives that $\mathcal D$ applied
to $F$ produces and that differ between the two sides. By the rule of Sec.~\ref{sec:reduction}, the latter are second
derivatives of level-1 variables, replaced by first derivatives of level-2 variables, as in $D_DD_CP\to D_D\mathcal P_C$. They
contribute $D_D(\mathcal P_C - D_CP) = D_DC^{\mathcal P}_C$.

\subsection{The constraint equations}

\paragraph{Level 1.} By \eqref{eq:rh}, \eqref{eq:rbeta}, \eqref{eq:rK} and \eqref{eq:rT}, with the true derivative $D_CP$ in both
$K$ and $T$:

\begin{equation}
  \begin{aligned}
  \big[\partial_rC^K_{CAB}\big]_{\langle AB\rangle}&=-\frac1r\,C^K_{CAB},\\
  \partial_rC^T_A&=-\frac18\,\sigma^{BC}C^K_{ABC},\\
  \partial_rZ^K&\overset{c}{=}-\frac1rZ^K.
  \end{aligned}
  \label{eq:cons1}
\end{equation}
In the trace-free equation for $C^K$, the $D_CP$ terms and the commutators acting on $\tilde h$ cancel. Its trace follows by differentiating $h^{AB}C^K_{CAB}=0$, which gives $h^{AB}\partial_rC^K_{CAB}=\sigma^{AB}C^K_{CAB}$. Thus the full derivative also contains $\tfrac12 h_{AB}\sigma^{EF}C^K_{CEF}$. Taking the angular curl of this term gives only terms algebraic in $C^K$ and $Z^K$, as do the commutators with $\partial_r$. By \eqref{eq:rUps}, with $\mathcal Q$ and $\mathcal T$ in place of $DQ$ and $DT$,
\begin{equation}
  \partial_rC^\Upsilon \overset{c}{=} 0 .
\end{equation}
These are ordinary differential equations in $r$ with algebraic right-hand sides.

\paragraph{Radial pair.} In \eqref{eq:XiR} the term $\tfrac{e^{2\beta}}2D^CS_{CAB}$ replaced
$\tfrac{e^{2\beta}}2D^C\partial_rK_{CAB}$. Every other term of $\partial_r$\eqref{eq:Pfinal} was treated by (a) or (b). Hence
\begin{equation}
  \tfrac r2\,\Xi C^R_{AB} \overset{c}{=} \frac{e^{2\beta}}2\,D^CC^S_{CAB}.
  \label{eq:consR}
\end{equation}
In \eqref{eq:rS} the term $\tfrac1rD_CR_{AB}$ replaced $\tfrac1rD_C\partial_rP_{\langle AB\rangle}$. Hence
\begin{equation}
  \partial_rC^S_{CAB} \overset{c}{=} \frac1r\,D_CC^R_{AB}.
  \label{eq:consS}
\end{equation}

\paragraph{Level-2 right-movers.} From \eqref{eq:rcQ}--\eqref{eq:rcK}, by the mechanism above,
\begin{equation}
  \partial_rC^{\mathcal K}_{DCAB} \overset{c}{=} \frac1r\,D_DC^{\mathcal P}_{CAB},\qquad
  \partial_rC^{\mathfrak Q} \overset{c}{=} 0,\qquad \partial_rC^{\mathfrak T} \overset{c}{=} 0 .
  \label{eq:consK}
\end{equation}
The $D C^{\mathcal P}$-terms of $C^{\mathcal Q}$ and $C^{\mathcal T}$ cancel in $C^{\mathfrak Q}$ and $C^{\mathfrak T}$, exactly as in
\eqref{eq:rfrak}.

\paragraph{$\mathcal P$.} The commutator terms give $\tfrac r2D_D(V/r)\,C^R$ and $-r(D_DU^E)\,C^{\mathcal P}_E$, both algebraic. The
second term of \eqref{eq:XicPfinal} replaced $D_DD_B\mathfrak q_A$ by $D_D\mathfrak Q_{BA}$, which gives $D_DC^{\mathfrak Q}$. In
$D_D\mathfrak g$ only modifications (a) occur. The first term replaced $\tfrac{e^{2\beta}}2D_DD^CK_{CAB}$ by
$\tfrac{e^{2\beta}}2D^C\mathcal K_{CDAB}$. By the computation in the proof of Lemma~\ref{res:slots},

\[
  \begin{aligned}
  &D^C\mathcal K_{CDAB}-D_DD^CK_{CAB}\\
  &\quad=D^CC^{\mathcal K}_{CDAB}+2D^CZ^K_{CDAB}\\
  &\qquad+(\text{algebraic in }C^K).
  \end{aligned}
\]
Hence
\begin{equation}
  \begin{aligned}
  \tfrac r2\,\Xi C^{\mathcal P}_{DAB}\overset{c}{=}{}&
    \frac{e^{2\beta}}2\,D^CC^{\mathcal K}_{CDAB}+e^{2\beta}D^CZ^K_{CDAB}\\
    &-\frac{e^{2\beta}}{r^2}\,D_D\big[C^{\mathfrak Q}_{(BA)}\big]_{\langle AB\rangle}.
  \end{aligned}
  \label{eq:consP}
\end{equation}

\subsection{The constraint system is symmetric hyperbolic}

Equations \eqref{eq:cons1}--\eqref{eq:consP} form a closed, linear, homogeneous first-order system for the constraint quantities.
The equations for $C^R$ and $C^{\mathcal P}$ transport these fields along $\Xi$. The others obey radial equations. The two pairs are $(C^R\mid C^S)$ and $(C^{\mathcal P}\mid C^{\mathcal K}; Z^K,C^{\mathfrak Q})$, with partners $C^S$ and $C^{\mathcal K}$ and $c_0=\tfrac r2e^{2\beta}$ in both. The equations for $Z^K$ and $C^{\mathfrak Q}$ contain no derivatives of a constraint, as required by condition (i). The fields $C^K$, $C^T$, $C^\Upsilon$ and $C^{\mathfrak T}$ have no angular couplings. By Lemma~\ref{res:block} the constraint system is symmetric hyperbolic. Its characteristic covectors again satisfy the null condition \eqref{eq:charcone} or $\xi_r=0$.

\subsection{Recovery of the Einstein equations}

When the constraints vanish, \eqref{eq:rh} and \eqref{eq:rbeta} give the linearised $E_{rr}$ equation \eqref{eq:lbeta}. With $Q$ defined by \eqref{eq:Qdef}, \eqref{eq:rQ} expresses $2r^2\delta E_{rA}$ as a linear combination of $C^K$ and $C^T$.

The angular trace $\delta(h^{AB}E_{AB})$ is a combination of $C^{\mathcal K}+DC^K$, $C^{\mathcal T}+DC^T$, $C^{\mathcal Q}$, $C^K$, $C^T$ and $C^\Upsilon$ by \eqref{eq:rVlev2}. The trace-free angular equation follows in the same way. By \eqref{eq:Ptransport} and \eqref{eq:Pfinal}, $\delta(e^{2\beta}E_{\langle AB\rangle})$ is a combination of the same quantities and $Z^K$.
Thus the four hierarchy equations hold. As in Sec.~\ref{sec:equations}, the linearised Bianchi identities about the vacuum background give $\delta E_{ur}=0$ and propagate $\delta E_{uA}=\delta E_{uu}=0$ from the worldtube. These last three conditions must hold for the metric induced by the evolution at $r=r_0$.

\paperresult{Theorem}{res:equivalence}{ (equivalence)} Suppose $C^R$ and $C^{\mathcal P}$ vanish on the initial null hypersurface $u=u_0$. On the surface where the radial integration starts, suppose that the constraints on the right-movers vanish and that the supplementary Einstein equations hold.
Then the solution of the reduced system satisfies all reduction constraints in the domain of dependence. Its level-0 fields
solve the linearised Einstein equations.

\emph{Proof.} The constraint system is linear, homogeneous and symmetric hyperbolic, with zero data. The energy estimate
of Sec.~\ref{sec:consequences} gives zero. The rest is the previous paragraph. $\square$

\section{Energy estimate for the linear evolution}
\label{sec:consequences}

The estimate compares the fields on a spacelike slice with the data supplied on the initial cone and at the worldtube. The distinction between these surfaces matters. The null cone provides data for the fields transported along $\Xi$. The radial equations take their starting values from the tube. A positive energy on a spacelike slice controls both sets of fields at once.

\subsection{The energy identity}

Write the reduced system of Sec.~\ref{sec:symmetric} as
\begin{equation}
  \begin{aligned}
  r\,\partial_u p-\frac V2\,\partial_r p+rU^AD_Ap&=\mathcal A^AD_Aw+\ell_p,\\
  \partial_r w&=\mathcal B^AD_Ap+\ell_w,
  \end{aligned}
  \label{eq:sysexplicit}
\end{equation}
where $\ell_p$ and $\ell_w$ are algebraic in $\mathbf w=(p,w)$. With the symmetriser of Theorem~\ref{res:linear}, define the densities
\[
  \mathfrak e \equiv p^\top H_p\,p,\qquad \mathfrak f \equiv w^\top H_w\,w ,
\]
and the current
\begin{equation}
  \begin{gathered}
  j^u=r\,\mathfrak e,\qquad j^r=-\frac V2\,\mathfrak e+\mathfrak f,\\
  j^A=rU^A\,\mathfrak e-2\,p^\top H_p\mathcal A^A w.
  \end{gathered}
  \label{eq:current}
\end{equation}

\paperresult{Proposition}{res:energy}{ (energy identity)} For every solution of \eqref{eq:sysexplicit},
\begin{equation}
  \partial_u j^u + \partial_r j^r + D_Aj^A = \mathbf w^\top\mathcal D\,\mathbf w ,
  \label{eq:balance}
\end{equation}
where $\mathcal D$ is a symmetric matrix built from the background, $\mathbf H$, its first derivatives and the algebraic terms $\ell_p$ and $\ell_w$. It is bounded on any region where the background is smooth and $r$ is bounded away from zero.

\emph{Proof.} Differentiating $\mathfrak e$ and $\mathfrak f$, the terms with derivatives of the fields on the left of \eqref{eq:balance} are
\[
  \begin{aligned}
  &2p^\top H_p\big(r\partial_u-\tfrac V2\partial_r+rU^AD_A\big)p\\
  &\quad+2w^\top H_w\partial_rw-2(D_Ap)^\top H_p\mathcal A^Aw\\
  &\quad-2p^\top H_p\mathcal A^AD_Aw.
  \end{aligned}
\]
By \eqref{eq:sysexplicit}, the first term equals $2p^\top H_p\mathcal A^AD_Aw$ and cancels the last, up to algebraic terms. The second term equals $2w^\top H_w\mathcal B^AD_Ap$ up to algebraic terms. It combines with the third to give $2(D_Ap)^\top\big[(H_w\mathcal B^A)^\top-H_p\mathcal A^A\big]w$, which vanishes by \eqref{eq:symcond}. The remaining terms are quadratic in $\mathbf w$ without derivatives. $\square$

The divergence $D_Aj^A$ integrates to zero over each closed cut $\mathcal S$. The measure \({\rm d}\Omega=\sqrt{\det h}\,{\rm d}^2x=\sqrt{\det q}\,{\rm d}^2x\) is independent of $u$ and $r$ by \eqref{eq:det}. Hence \eqref{eq:balance} integrates over any region
bounded by surfaces of constant $u$, $r$ and $t(u,r)$ without angular boundary terms.

\paragraph{Fluxes.} For a boundary piece with outward conormal $\nu=\nu_u\,{\rm d}u+\nu_r\,{\rm d}r$, the outward flux density is
\begin{equation}
  j^\mu\nu_\mu=\Big(r\,\nu_u-\frac V2\,\nu_r\Big)\,\mathfrak e+\nu_r\,\mathfrak f .
  \label{eq:flux}
\end{equation}

The signs can be understood from the two transport directions. At the inner boundary the outward conormal is $-{\rm d}r$. When $V>0$, the ingoing null normal points to smaller $r$, so the $\Xi$ fields travel out of the domain there. The $\partial_r$ fields travel into the domain and need data. On an outgoing cone, the radial direction is tangent to the cone and carries no flux across it.

On an outgoing cone $u=u_1$ with conormal ${\rm d}u$, the flux density is $r\mathfrak e$. On a slice $t=u+r/\lambda$ it is $(r-V/2\lambda)\mathfrak e+\mathfrak f/\lambda$, which is positive definite for $\lambda>\max(0,V/2r)$. At the inner surface $r=r_0$, the radial fields always enter the domain with density $\mathfrak f$. The fields transported along $\Xi$ leave the domain where $V>0$ and enter it where $V<0$.

\subsection{The characteristic initial-boundary value problem}

Let $\mathcal V=\{u\ge u_0,\ r\ge r_0,\ t\le t_1\}$, including the full angular cuts. We write $\Sigma_t$ for the slices of constant $t=u+r/\lambda$ and take
$\lambda > \max(0,V/2r)$ throughout $\mathcal V$. The corner sphere lies at $t_c=u_0+r_0/\lambda$. The boundaries are shown in Fig.~\ref{fig:cone-worldtube} (see also Fig.~1 of Ref.~\cite{Gundlach2024}).

\paragraph{Linear energy estimate.} Every solution of the linearised reduced system in $\mathcal V$ satisfies
\begin{align}
  &\int_{t = t_1}\!\Big[\Big(r - \frac V{2\lambda}\Big)\mathfrak e + \frac{\mathfrak f}\lambda\Big]
  + \int_{r = r_0,\ V>0}\frac V2\,\mathfrak e \nonumber\\
  &\le e^{C_E(t_1-t_c)}\Big(\int_{u=u_0}r\,\mathfrak e+\int_{r=r_0}\mathfrak f+\int_{r=r_0,\ V<0}\frac{|V|}{2}\,\mathfrak e\Big),
  \label{eq:estimate}
\end{align}
The cone and slice integrals use \({\rm d}r\,{\rm d}\Omega\), and the tube integrals use \({\rm d}u\,{\rm d}\Omega\). The rate $C_E$ depends only on $\sup_{\mathcal V}|\mathcal D|$ and on the lower bound of the density on the $t$-slices.

\emph{Proof.} Integrate \eqref{eq:balance} over $\mathcal V\cap\{t\le t'\}$ and use \eqref{eq:flux} on each boundary piece. Bound the
volume term by $\sup|\mathcal D|$ times the energy on the slices, and apply Gronwall's lemma, as in
Refs.~\cite{Friedrichs1954, Gundlach2024}. $\square$

On a compact region with $r\ge r_0>0$, the energy on $\Sigma_t$ is equivalent to the squared $L^2$ norm of the reduction variables. The initial flux controls $P$, $R$ and $\mathcal P$ on the cone. For a timelike worldtube, the flux involving the actual boundary data is estimated with the boundary condition of Theorem~\ref{res:spacelike}. On the kernel of that boundary operator, the positive flux in the $S$ block is bounded by the outgoing flux in the $\mathcal P$ block. The block weights can be chosen so that this leaves a strictly outgoing flux. With nonzero boundary data, the same calculation bounds the incoming contribution by the squared norm of those data. Thus the integrated energy estimate controls the solution on the spacelike slices by the data on the cone and tube. Applied to a difference, it gives uniqueness and continuous dependence for the linear evolution. Sec.~\ref{sec:charproblem} treats existence.

\paragraph{Higher derivatives.} The derivatives $\partial_u$ and $D_A$ are tangent to the tube. Only $D_A$ is also tangent to the initial cone. Commuting the equations with these derivatives through order $s$ gives the same principal part, with derivatives of the background entering the source. For a derivative $Z$ of this kind, the incoming cone flux is the integral of $r|Zp|_{H_p}^2$ on $\mathcal N$. Thus the differentiated estimate uses the cone fluxes of the reconstructed derivatives, including $\partial_u^jp|_{\mathcal N}$, and the corresponding derivatives of the tube data. Lemma~\ref{res:jets} determines these cone values from smooth compatible data.

\subsection{The norm, and comparison with Gundlach's}

On a bounded interval $r_0\le r\le r_1$ in Schwarzschild, with $r_0>0$, the energy in \eqref{eq:estimate} bounds the quantities in Gundlach's norm \cite{Gundlach2024}. The full angular derivatives in our system also have a simple relation to the divergence and curl variables in his, when evaluated on metric perturbations. On the round sphere, for
every trace-free symmetric tensor $Y_{AB}$,
\begin{equation}
  \int_{S^2}|DY|^2\,{\rm d}\Omega + 2\int_{S^2}|Y|^2\,{\rm d}\Omega = 2\int_{S^2}|\operatorname{div}Y|^2\,{\rm d}\Omega ,
  \label{eq:S2identity}
\end{equation}
so the divergence of a trace-free tensor controls its full gradient. For one-forms, divergence and curl control the full
gradient (there are no harmonic one-forms on $S^2$). Applying these elliptic estimates on each cut, Gundlach's divergence and
curl variables control the full gradients $D\tilde h$, $DP$, $D\tilde U$ and $DQ$ on constraint-satisfying fields. They also control $DD\tilde h$ and $DD\tilde\beta$ through the double divergence and curl-divergence of $\tilde h$, the Laplacian of $\tilde\beta$, and lower-order terms.
Also, $S = \partial_rD\tilde h$ is algebraic in $DP$, $D\tilde h$ and $\tilde h$ by \eqref{eq:rK}.

These full gradients give a local first-order system whose principal part is symmetric after multiplication by the symmetriser. The extra derivative controlled by the estimate on Schwarzschild is $R=\partial_r P$, a second radial derivative of the angular metric. It enters the initial cone norm as well. The angular regularity of the gauge variables is still different from that of $h_{AB}$. For instance, the energy contains $\tilde V$ but contains no angular derivative of $\tilde V$.

The energy on $t=u+r/\lambda$ stays positive wherever $\lambda>\max(0,V/2r)$. This choice also permits slices through regions with $V=0$. The boundary calculation for a timelike worldtube uses $V>0$ on the tube itself.

\section{The nonlinear equations}
\label{sec:nonlinear}

The linear construction suggests how to write the full Einstein equations as a first-order system. At a nonlinear state the angular metric determines both the trace-free projection and the connection on the cuts. Thus differentiating a projection, or differentiating with the metric connection, may differentiate the unknowns themselves. We use a fixed connection to define the independent variables and keep the difference between the two angular connections as an algebraic expression in those variables.

One can then compare the principal part of the nonlinear equations at a given state with the linear equations evaluated at that state. The comparison is a linear change of perturbation variables whose coefficients depend on the state. It brings over the linear symmetriser and explains why the same boundary flux calculation can be used for the nonlinear problem.

\subsection{Reference connection and variables}

Let $\mathring D$ be the Levi-Civita connection of the unit round reference metric $q_{AB}$ of Sec.~\ref{sec:equations}. The physical angular metric $h_{AB}$ may have nonconstant curvature. Since $\mathring D$ is independent of $u$ and $r$,
\begin{equation}
  [\partial_r,\mathring D_A] = [\partial_u,\mathring D_A] = 0 .
  \label{eq:refcomm}
\end{equation}
We write $\mathring\Xi=2\partial_u-(V/r)\partial_r+2U^A\mathring D_A$ for transport with the reference connection. It acts as $\Xi$ on scalars.
The connection $D$ of $h_{AB}$ differs from $\mathring D$ by the tensor
\[
  \mathsf C^C{}_{AB} = \tfrac12 h^{CD}\big(\mathring D_Ah_{DB} + \mathring D_Bh_{DA} - \mathring D_Dh_{AB}\big),
\]
which is algebraic in $h$ and $\mathring Dh$.

We use the same names for the nonlinear counterparts of the reduction variables of Secs.~\ref{sec:reduction} and \ref{sec:level2}. In the nonlinear definitions, angular derivatives use $\mathring D$:
\begin{align*}
  &\beta,\ h_{AB},\ U^A,\ V \quad (\det h=\det q),\\
  &\Pi_{AB}=r\partial_r h_{AB},\qquad T_A=\mathring D_A\beta,\\
  &Q_A=r^4e^{-2\beta}h_{AB}\partial_r U^B-2r^2T_A,\\
  &K_{CAB}=\mathring D_Ch_{AB},\qquad \Upsilon^A{}_B=\mathring D_BU^A,\\
  &R_{AB}=\partial_r\Pi_{AB},\qquad S_{CAB}=\partial_rK_{CAB},\\
  &\mathcal P=\mathring D\Pi,\quad \mathcal Q=\mathring DQ,\quad
   \mathcal T=\mathring DT,\quad \mathcal K=\mathring DK.
\end{align*}
$\Pi_{AB}$ is trace-free with respect to $h_{AB}$, because $h^{AB}\partial_rh_{AB} = 0$. Linearising $\Pi$ gives
$r\partial_r\tilde h = P - \tilde h$. The other variables linearise to those of the linear theory, up to terms algebraic in the
perturbations, since $\mathsf C^C{}_{AB}$ is algebraic.

\subsection{The reduced system is quasilinear}

The linear reduction has three ingredients. We (i) differentiate the hierarchy with $D_C$ or $\partial_r$, (ii) replace selected derivatives by the variables that represent them, and (iii) add combinations of the reduction constraints, in particular the curl constraints in Lemmas~\ref{res:laplacian} and~\ref{res:slots}.
We apply the same operations to the nonlinear hierarchy \eqref{eq:beta}--\eqref{eq:evE}. The result, displayed in full in Appendix~\ref{sec:nlrows}, is a first-order system
\begin{equation}
  \mathbf A^\mu(\mathbf w)\,\partial_\mu\mathbf w = \mathbf f(\mathbf w,r,x^A),
  \label{eq:quasilinear}
\end{equation}
with $\mathbf A^\mu$ and $\mathbf f$ smooth in the variables, in $r$ and in the background structure $q$. It is \emph{quasilinear}.
Its $u$-coefficient $\mathbf A^u$ is not diagonal: the left-mover rows contain $\partial_uh$ as well as $\partial_u\Pi$.

\paragraph{Where $\partial_uh$ enters.} The variable $\Pi = r\partial_rh$ is not the nonlinear counterpart of the linear $P$. Write $X_{AB}=h_{AB}+\Pi_{AB}$. On the constraint surface $X_{AB}=\partial_r(rh_{AB})$, and the first term of \eqref{eq:evE} is $r\partial_r(r\partial_uh_{AB}) = r\partial_uX_{AB}$.
Since $h^{AB}\Pi_{AB}=0$ and $h^{AB}\partial_uh_{AB}=0$, its trace-free part with respect to the current $h$ is
\begin{equation}
  r\big(\partial_uX\big)_{\langle AB\rangle} = r\,\partial_u\Pi_{AB} + r\,\partial_uh_{AB} - \tfrac r2\,h_{AB}\,\Pi^{CD}\partial_uh_{CD}.
  \label{eq:dhterm}
\end{equation}
So the $\Pi$-row contains the $u$-derivative of the right-mover $h$. This is a matter of variables: by \eqref{eq:Tmap} below, the right-hand side of
\eqref{eq:dhterm} is $r\partial_u$ applied to the linear variable $P_{\langle AB\rangle}$, with the coefficients frozen at the state.

\subsection{Symmetric hyperbolicity}

\paperresult{Theorem}{res:nonlinear}{} At every state with $r>0$, the nonlinear reduced system is symmetrisable. Write $\bar{\mathbf C}^\mu$ for the linear block matrices of \eqref{eq:Cmu} evaluated at that state. Let $\bar{\mathbf H}$ be the
symmetriser of Theorem~\ref{res:linear} for the metric of $\mathbf w$, including the one-way couplings to
$\mathring DV$ and $\mathring DU$ under hypothesis (iii) of Lemma~\ref{res:block}. Then the matrix
\begin{equation}
  \mathbf M(\mathbf w) \equiv \mathsf T(\mathbf w)^{\!\top}\,\bar{\mathbf H}(\mathbf w)
\end{equation}
makes every $\mathbf M\mathbf A^\mu$ symmetric, and $\mathbf M\mathbf A^\mu\partial_\mu t$ positive on the slices of Sec.~\ref{sec:symmetric}.
The matrix $\mathbf M$ depends smoothly on $\mathbf w$. The characteristic covectors are the null covectors of the metric of $\mathbf w$ and those with $\xi_r=0$, as in Sec.~\ref{sec:symmetric}.

\emph{Proof.} By \eqref{eq:AT}, $\mathbf M\mathbf A^\mu=\mathsf T^\top\bar{\mathbf H}\bar{\mathbf C}^\mu\mathsf T$, which is symmetric because
$\bar{\mathbf H}\bar{\mathbf C}^\mu$ is. Positivity transfers by the same congruence, since $\mathsf T$ is invertible. The couplings to
$\mathring DV$ and $\mathring DU$, from $[\Xi,D]$ and from the coefficients, are one-way: $V$ and $U$ see no derivative of a left-mover.
For $r>0$, $c_0=\tfrac r2 e^{2\beta}$ is positive. The trace formula for $\eta$ in Lemma~\ref{res:block} is smooth in the state, as are $\mathsf T$ and the maps $L_i$. $\square$

\paragraph{Remark.} In the variables $(h,\Pi,\ldots)$, $\mathbf M$ is not block-diagonal between left- and right-movers. It couples
$\Pi$ to $h$ exactly so as to absorb the $u$-derivatives of $h$ in \eqref{eq:dhterm}. The energy density is
$\delta\mathbf w^\top \mathsf T^\top\bar{\mathbf H}\,\bar{\mathbf C}^t\mathsf T\,\delta\mathbf w$: the linear energy evaluated on $\mathsf T\delta\mathbf w$. For the energy
estimates of $H^s$ norms, applied to derivatives of the solution, only the principal part is needed, and $\mathbf M$ acts on those
derivatives pointwise.

\subsection{Constraint propagation}
\label{sec:nlconstraints}

\paragraph{The constraint quantities.} For the independent fields, the constraints are
\begin{align*}
  C^\Pi&=\Pi-r\partial_rh,&
  C^T&=T-\mathring D\beta,\\
  C^K&=K-\mathring Dh,&
  C^\Upsilon&=\Upsilon-\mathring DU,\\
  C^R&=R-\partial_r\Pi,&
  C^S&=S-\partial_r K,\\
  C^{\mathcal P}&=\mathcal P-\mathring D\Pi,&
  C^{\mathcal K}&=\mathcal K-\mathring DK,\\
  C^{\mathcal Q}&=\mathcal Q-\mathring DQ,&
  C^{\mathcal T}&=\mathcal T-\mathring DT ,\\
  \intertext{with the shift constraint given by}
  C^Q&=Q-r^4e^{-2\beta}h\,\partial_rU+2r^2\mathring D\beta .
\end{align*}
Their combinations $C^{\mathfrak Q}$ and $C^{\mathfrak T}$ use the contractions in \eqref{eq:frakQT}. The curl of $C^K$ with the reference connection is
\[
  \begin{aligned}
  Z^K_{BCAE}&=\mathring D_{[B}C^K_{C]AE}\\
            &=\mathring D_{[B}K_{C]AE}-\tfrac12[\mathring D_B,\mathring D_C]h_{AE}.
  \end{aligned}
\]
Write $\mathbf C=\mathbf w-\mathbf D(\mathbf w_{\rm met})$, where $\mathbf D(\mathbf w_{\rm met})$ collects the fields reconstructed from the metric variables $\mathbf w_{\rm met}=(\beta,h,U,V)$.

\paragraph{Their equations.} For each row,
$\mathcal O_k\mathbf C_k=\big[F_k(\mathbf w)-F_k(\mathbf D)\big]+\big[F_k(\mathbf D)-\mathcal O_k\mathbf D_k\big]$, with $F_k$ the rest of the row.
The first bracket contains first derivatives of $\mathbf C$ and terms linear in $\mathbf C$ itself. The second is the Einstein term given with the row, since the row is an identity on $\mathbf D(\mathbf w_{\rm met})$. As in Sec.~\ref{sec:constraints}, the equations that define the variables express these Einstein terms linearly in $\mathbf C$ and its derivatives.
Derivatives of $\mathbf C$ arise only where a replacement or a representative differs from the true derivative. These are the same
places as in the linear theory, by Proposition~\ref{res:pointwise}. Two cases show the mechanism.

For $C^R$, start with the $R$-row, which is $r\partial_r\big[r^{-1}\cdot\eqref{eq:nlPi}\big]$, formed from \eqref{eq:nlPi} before transcription. Its only
        replacement under a derivative is $\partial_rK\to S$ in $D_CK$; in $D_B\mathfrak q$ the $r$-derivative is replaced by the algebraic
        expression for $\partial_r\mathfrak q$. Every other replacement acts on undifferentiated terms. The transcription terms of
        \eqref{eq:nlPi} are multiples of $C^K$, so their $r$-derivative is algebraic by \eqref{eq:cons1}. Hence
        \[
          \tfrac r2\,\Xi C^R_{AB}\overset{c}{=}\tfrac12e^{2\beta}h^{CE}D_CC^S_{EAB},
        \]
        with no term $\mathring DC^{\mathcal P}$. The reason is the same as in the linear case: \eqref{eq:nlPi} contains no level-2 variable
        except through $\mathfrak g$, whose level-2 content is $h^{CA}\mathfrak Q_{CA}$, by \eqref{eq:nlV}. So the $R$-row never differentiates a
        replaced $\mathring D\Pi$.

For $C^{\mathcal P}$, the replacements $D_DD^CK\to D^C\mathcal K_{CD}$ (with Lemma~\ref{res:slots}) and $D_DD_B\mathfrak q_A\to D_D\mathfrak Q_{BA}$
        give \eqref{eq:consP} with $D$ in place of the background connection. There is one addition. The $\mathcal P$-row is formed from
        \eqref{eq:nlPi} before transcription, while the $\Pi$-row that holds is transcribed, so $D_D$ of its transcription terms appears.
        Those of $D_B\mathfrak q$ are absorbed by the variables $\tilde C$ below; those of $D_CK$ are not. In the variables
\begin{widetext}
        \[
          \begin{aligned}
          \tilde C^{\mathcal P}_{DAB}&=C^{\mathcal P}_{DAB}+C^K_{DAB}-\tfrac12h_{AB}\Pi^{EF}C^K_{DEF},\\
          \tilde C^{\mathfrak Q}_{CA}&=C^{\mathcal Q}_{CA}+r^2h^{BE}\big(C^{\mathcal K}_{CBAE}-\mathsf C^F{}_{BA}C^K_{CFE}-\mathsf C^F{}_{BE}C^K_{CAF}\big),
          \end{aligned}
        \]
        which are the linear constraint quantities evaluated on $\mathsf T(\mathbf w)\mathbf C$, the result is
        \begin{equation}\label{eq:nlconsP}
        \begin{aligned}
          \tfrac r2\,\Xi\tilde C^{\mathcal P}_{DAB}\overset{c}{=}{}&\tfrac{e^{2\beta}}2D^CC^{\mathcal K}_{CDAB}+e^{2\beta}D^CZ^K_{CDAB}
          -\frac{e^{2\beta}}{r^2}D_D\big[\tilde C^{\mathfrak Q}_{(BA)}\big]_{\langle AB\rangle}\\
          &-\tfrac12e^{2\beta}\Big[h^{CE}\big(\mathsf C^F{}_{EA}D_DC^K_{CFB}+\mathsf C^F{}_{EB}D_DC^K_{CAF}\big)\Big]_{\langle AB\rangle}.
        \end{aligned}
        \end{equation}
\end{widetext}
        The last term is a one-way coupling to the angular derivatives of $C^K$. The linear system has no such term, because it
        has no transcription.
Altogether, at every state the principal part of the constraint system is that of \eqref{eq:cons1}--\eqref{eq:consS} and
\eqref{eq:consK} about the metric of $\mathbf w$, together with \eqref{eq:nlconsP}. The level-1 constraints obey radial equations with algebraic right-hand sides. The two pairs are $(C^R\,|\,C^S)$ and $(\tilde C^{\mathcal P}\,|\,C^{\mathcal K})$. The second has the one-way couplings of \eqref{eq:consP} and the coupling to $\mathring DC^K$ in \eqref{eq:nlconsP}. The equation for $C^R$ contains no $\mathring DC^{\mathcal P}$.
In the variables $\tilde{\mathbf C}$ (the linear constraint quantities evaluated on $\mathsf T(\mathbf w)\mathbf C$), this is the block form of
Sec.~\ref{sec:constraints}, with $C^K$ as one more right-mover of the $\mathcal P$-block. Since $\partial_rC^K\overset{c}{=}0$ contains no
derivative of a constraint, condition (i) of Lemma~\ref{res:block} holds for it. By Lemma~\ref{res:block}, the constraint system is therefore symmetrised by
the matrix of \eqref{eq:Hw}, with $C^K$ among the $x_i$, evaluated at $\mathbf w$. The lower-order coefficients involve
$\mathbf w$ and $\partial\mathbf w$ and are bounded for a smooth solution on a compact collar. The constraint energy estimate then propagates vanishing constraints from the data, with the boundary condition of Sec.~\ref{sec:ibvp}. The resulting metric satisfies the main Bondi--Sachs equations. The Bianchi identities propagate the supplementary equations when they hold on the worldtube.

\section{The cone--worldtube initial-boundary value problem}
\label{sec:ibvp}

We first give the data in terms of the metric. This makes clear which relations are enforced by prescribing traces on the cone and the tube, and which have to be satisfied by the evolution. We then show how the boundary condition controls the energy, and use existence from a spacelike slice to obtain a solution above the initial cone.

\subsection{Data in Bondi--Sachs variables}
\label{sec:worldtube-data}

Let $\mathcal N=\{u=u_0,\ r\ge r_0\}$ be the initial cone and $\mathcal B=\{r=r_0,\ u\ge u_0\}$ the inner boundary. The tube is timelike when $V>0$ there, since $g^{rr}=e^{-2\beta}V/r$. We assume $V$ is bounded away from zero on the part of the tube under consideration.

\paragraph{Initial cone.}
On $\mathcal N$ we give $h_{AB}$ with the determinant fixed by \eqref{eq:det}. This determines the initial values of the variables containing retarded-time derivatives in their evolution equations:
\begin{equation}
  \begin{gathered}
  \Pi_{AB}=r\partial_r h_{AB},\qquad R_{AB}=\partial_r\Pi_{AB},\\
  \mathcal P_{CAB}=\mathring D_C\Pi_{AB}.
  \end{gathered}
  \label{eq:conedata}
\end{equation}
The angular metric at the initial sphere must agree with the one on the tube. The remaining metric functions on the cone are found from the radial equations for $\beta$, $Q_A$, $U^A$ and $V$, using their values at that sphere. The other reduction variables on the cone are then obtained from their definitions. In particular, the data on the cone satisfy the reduction constraints.

\paragraph{Worldtube.}
On each cut of $\mathcal B$ we prescribe the angular metric and the integration constants for the radial hierarchy. In the variables of Sec.~\ref{sec:nonlinear}, these are
\begin{equation}
    \begin{gathered}
    h_{AB},\qquad \beta,\qquad U^A,\qquad V,\\
    Q_A=r_0^4 e^{-2\beta}h_{AB}\partial_r U^B-2r_0^2\partial_A\beta .
    \end{gathered}
    \label{eq:tubedata}
\end{equation}
Equivalently, we may give $\partial_r U^A$ in place of $Q_A$. The variables $K$, $T$, $\Upsilon$, $\mathcal K$, $\mathcal T$ and $\mathcal Q$ on the tube are angular derivatives of these traces. The remaining boundary condition follows from the definition of $S$:
\begin{equation}
    S_{CAB}-r_0^{-1}\mathcal P_{CAB}=0 .
    \label{eq:tubes}
\end{equation}
Indeed, commuting the fixed connection $\mathring D$ through $\partial_r$ gives $\partial_r K=r^{-1}\mathring D\Pi$ when the reduction constraints hold. At a timelike worldtube, $\mathcal P$ is carried to the tube by the evolution. Equation~\eqref{eq:tubes} uses this value to set $S$. The boundary flux calculation below shows why the outgoing value of $\mathcal P$ can be used in an estimate for $S$. The linear data and boundary conditions follow by varying \eqref{eq:conedata}--\eqref{eq:tubes} about the background.

\paragraph{Supplementary equations.}
These prescriptions give data for the reduced evolution. To obtain a vacuum spacetime we also require the supplementary Einstein equations on the worldtube. For a timelike tube their geometric form is \cite{Winicour2011}. Let $\gamma_{ij}$ be the metric induced on the tube, $\mathsf D$ its connection and $\mathsf K_{ij}$ its extrinsic curvature, with $\mathsf K=\gamma^{ij}\mathsf K_{ij}$. In the coordinates $(u,x^A)$ on the tube,
\begin{equation}
   \mathsf K_{ij}=-\frac{\Gamma^{r}_{ij}}{\sqrt{g^{rr}}},\qquad
   \mathsf D_j(\mathsf K^j{}_i-\delta^j{}_i\mathsf K)=0.
   \label{eq:tubecodazzi}
\end{equation}
The first formula uses the unit normal pointing toward increasing $r$. The second is the normal--tangential projection of the Einstein equations by the Codazzi identity. The cosmological constant drops out of this projection. Once the main Bondi--Sachs equations hold, the Bianchi identities give the remaining Einstein equations from \eqref{eq:tubecodazzi}.

The angular components of $\mathsf K_{ij}$ show why this is a condition on the evolved metric. The radial part of the Christoffel symbol in \eqref{eq:tubecodazzi} contributes $\tfrac12\sqrt{g^{rr}}\,\partial_r(r^2h_{AB})$ to $\mathsf K_{AB}$. Its trace-free part contains the shear $\partial_r h_{AB}$. This derivative is determined by the evolution and can change when radiation from the initial cone reaches the tube \cite{Winicour2011}.

The existence and energy estimates below concern the reduced evolution with the traces \eqref{eq:tubedata} prescribed. In a matching calculation, the data can come from a spacelike evolution and the supplementary equations can be checked using the matched tube geometry. A boundary problem that solves for the traces from the supplementary equations at the same time as it evolves the exterior requires an analysis of that coupled system.

\subsection{The boundary flux and spacelike existence}

We use the slices $\Sigma_t$ defined above with $\lambda>\max(0,V/2r)$ throughout the region considered, and take $s\ge3$ to be an integer.

\paperresult{Theorem}{res:estimate}{ (a priori estimate and uniqueness)} Consider a smooth solution of \eqref{eq:quasilinear} in the region $\mathcal V$ of Sec.~\ref{sec:consequences}, with smooth compatible data, boundary condition \eqref{eq:bop} and $|V|\ge v_*>0$ on the tube. The differentiated energy through order $s$ on $\Sigma_t$ is bounded by the corresponding cone fluxes and tube data. Two smooth solutions with the same data coincide.

\emph{Proof.} For a differentiated field $Z\mathbf w$, the multiplier is $\mathbf M_{\boldsymbol\mu}(\mathbf w)$ of Theorem~\ref{res:nonlinear} with the block weights chosen below. Its cone flux is the integral of $r$ times the weighted squared norm of the left-moving part of $\mathsf T(\mathbf w)Z\mathbf w$. In particular, commuting $\partial_u$ uses transverse derivatives on $\mathcal N$ supplied by Lemma~\ref{res:jets}. On the tube, derivatives tangent to the tube give the corresponding derivatives of the prescribed data in \eqref{eq:bop}. The boundary estimate follows from \eqref{eq:bdryform} with these weights.

Near the tube, the radial rows and, since $|V|$ is bounded below there, the $\Xi$ rows recover normal derivatives from tangential ones. In the interior one may commute derivatives tangent to $\Sigma_t$ directly. The energy identity with the commutator sources then gives the estimate by the usual product bounds~\cite{Kato1975} and Gronwall's lemma. The constants can be chosen uniformly down to the corner when the coefficients and the required derivatives are bounded on a fixed collar and the slice energy and boundary estimate have uniform positive lower bounds there. For uniqueness, the difference satisfies a linear system with the principal coefficients of one solution and homogeneous boundary conditions. The radial hierarchy, started with the common corner data, gives zero difference on the initial cone. Its $L^2$ estimate gives zero. $\square$

\paragraph{Relative weights in the energy.}
The condition \eqref{eq:tubes} relates an incoming field to an outgoing field. We can handle this coupling because the symmetriser of the interior equations has some freedom. Each of the three groups of equations can be given its own positive weight. At the tube we choose the weight of the radial pair small enough that its incoming flux is controlled by the flux of the outgoing field $\mathcal P$.
The principal part $\bar{\mathbf C}^\mu$ couples variables within each of the three blocks of Lemma~\ref{res:block}. The first is $(P\,|\,K;\ \mathfrak q,\hat T)$, the radial pair is $(R\,|\,S)$, and the last is $(\mathcal P\,|\,\mathcal K;\ \mathfrak Q,\mathfrak T,\tilde V,\Upsilon)$.
Denote the weights of these blocks by $\mu_1$, $\mu_{RS}$ and $\mu_2$, respectively. The remaining right-movers enter no principal coupling. Hence $\bar{\mathbf H}_{\boldsymbol\mu}=\operatorname{blockdiag}(\mu_b\bar{\mathbf H}_b)$ symmetrises
$\bar{\mathbf C}^\mu$ for any positive block weights $\boldsymbol\mu=(\mu_b)_b$, and Theorem~\ref{res:nonlinear} holds with $\mathbf M_{\boldsymbol\mu}=\mathsf T^\top\bar{\mathbf H}_{\boldsymbol\mu}$. The same is true for the
constraint system, whose blocks are $(C^R|C^S)$ and $(\tilde C^{\mathcal P}|C^{\mathcal K};\ldots)$, because there is no coupling of $C^R$ to
$\mathring DC^{\mathcal P}$. At $r=r_0$ the boundary form is
\begin{equation}\label{eq:bdryform}
  \begin{gathered}
  \delta\mathbf w^\top \mathsf T^\top\bar{\mathbf H}_{\boldsymbol\mu}\bar{\mathbf C}^r\mathsf T\,\delta\mathbf w\\
  =\sum_b\mu_b\Big(-\tfrac V2|\zeta_{L,b}|^2+\zeta_{R,b}^\top H_{w,b}\,\zeta_{R,b}\Big),\\
  \boldsymbol\zeta=\mathsf T(\mathbf w)\,\delta\mathbf w .
  \end{gathered}
\end{equation}
We use the transformed perturbations $\boldsymbol\zeta$ in the boundary form \eqref{eq:bdryform}.

\paperresult{Theorem}{res:spacelike}{ (local existence, spacelike data)} Let $V\ne0$ on $r=r_0$. On $r=r_0$ define the boundary operator, in independent
components,
\begin{widetext}
\begin{equation}\label{eq:bop}
  b(\mathbf w)=\begin{cases}\big(\text{the right-movers other than }S,\ \ S-r^{-1}\mathcal P\big)&\text{where }V>0,\\[1mm]
  \mathbf w&\text{where }V<0.\end{cases}
\end{equation}
\end{widetext}
\begin{enumerate}
  \item[(i)] \emph{(The forced reduced problem.)} Prescribe initial data $\mathbf w_0\in H^s(\Sigma_{t_0})$ satisfying the algebraic trace relations \eqref{eq:nltraces}, together with a bulk source $\mathbf F\in H^s$ and boundary data $\mathbf g\in H^s([t_0,t_0+T_0]\times S^2)$. We require compatibility of $(\mathbf w_0,\mathbf F,\mathbf g)$ to order $s-1$ at the corner. The initial data may have nonzero differential reduction constraints.
        Then there are $t_1>t_0$ and a unique $\mathbf w\in C([t_0,t_1];H^s)$ with
        $\mathbf A^\mu(\mathbf w)\partial_\mu\mathbf w-\mathbf f(\mathbf w,r,x^A)=\mathbf F$ and $b(\mathbf w)=\mathbf g$ on $r=r_0$.
  \item[(ii)] \emph{(The physical problem.)} Let $\mathbf F=0$. Where $V>0$, the $S$-component of $\mathbf g$ is zero by \eqref{eq:tubes}. Suppose all reduction constraints vanish on $\Sigma_{t_0}$, with transverse derivatives evaluated using the equations. On $\{r=r_0\}$ the prescribed data satisfy the tangential relations
\[
 \begin{aligned}
 K&=\mathring Dh,& T&=\mathring D\beta,& \Upsilon&=\mathring DU,\\
 \mathcal K&=\mathring DK,&\mathcal Q&=\mathring DQ,&\mathcal T&=\mathring DT .
 \end{aligned}
\]
Where $V<0$, the boundary data prescribe every field, including $\mathbf g_S=S=r_0^{-1}\mathcal P$. They also satisfy $\mathcal P=\mathring D\Pi$ and $R=\partial_r\Pi$, with $\partial_r\Pi$ evaluated using the $\Pi$-equation.
        Then the reduction constraints of the solution vanish. If the supplementary Einstein equations also hold on $r=r_0$, the
        solution solves the Einstein equations in Bondi gauge.
\end{enumerate}
In (ii), some prescribed components are tangential derivatives of others. The hypothesis $\mathbf g\in H^s$ therefore entails additional
angular regularity of the underlying fields along the boundary, for example $h\in H^s$ with $\mathring Dh,\mathring D\mathring Dh\in H^s$.
Given $K=\mathring Dh$, the condition $S=r^{-1}\mathcal P$ coincides with the right-hand side of \eqref{eq:nlK} with $\mathring D\Pi$ replaced by
$\mathcal P$:
\begin{equation}\label{eq:Sbc}
  \begin{aligned}
  S_{CAB}=\frac1r\Big[&\mathcal P_{CAB}+(\mathring D_Ch_{AB}-K_{CAB})\\
     &-\tfrac12h_{AB}\Pi^{EF}(\mathring D_Ch_{EF}-K_{CEF})\Big].
  \end{aligned}
\end{equation}

\emph{Proof.} We first check the boundary flux. Where $V<0$, $b$ fixes every field, and the kernel of its linearisation is zero. Where $V>0$, the
        kernel consists of the $\delta\mathbf w$ with
        \[
          \begin{gathered}
          \delta h=\delta\beta=\delta U=\delta V=\delta Q=\delta T=0,\qquad\\
          \delta K=\delta\Upsilon=\delta\mathcal Q=\delta\mathcal T=\delta\mathcal K=0,\\
          \delta S=r^{-1}\delta\mathcal P .
          \end{gathered}
        \]
        The trace relations are consistent with this: the trace of $\delta S$ is $r^{-1}K\!:\!\delta\Pi$, and that of $\delta\mathcal P$ is
        $K\!:\!\delta\Pi$. On this kernel, \eqref{eq:Tmap} gives
        \begin{align*}
          (\zeta_{\mathcal P})_{CAB}&=\delta\mathcal P_{CAB}-2\mathsf C^E{}_{C(A}\delta\Pi_{B)E},\\
          (\zeta_S)_{CAB}&=\delta S_{CAB}-\frac2r\mathsf C^E{}_{C(A}\delta\Pi_{B)E}.
        \end{align*}
        Thus $\zeta_S=r^{-1}\zeta_{\mathcal P}$ on the kernel. The entries of the other right-movers involve right-movers only, so they vanish. With $c_0=\frac r2e^{2\beta}$,
        \eqref{eq:bdryform} restricted to the kernel is
        \[
          -\frac V2\big(\mu_1|\zeta_P|^2+\mu_{RS}|\zeta_R|^2+\mu_2|\zeta_{\mathcal P}|^2\big)+\mu_{RS}\frac{c_0}{r^2}|\zeta_{\mathcal P}|^2 .
        \]
        If
        \[
          \mu_{RS}\le\frac{Vr\,e^{-2\beta}}2\,\mu_2,
        \]
        this is at most $-\frac V4\big(\mu_1|\zeta_P|^2+\mu_{RS}|\zeta_R|^2+\mu_2|\zeta_{\mathcal P}|^2\big)$. The kernel has the dimension of the
        left-moving block, so $b$ is strictly dissipative. It is non-characteristic, since $\mathsf T^\top\bar{\mathbf H}_{\boldsymbol\mu}\bar{\mathbf C}^r\mathsf T$ is
        invertible for $V\ne0$. On a neighbourhood of the data on which $V\ge v_*>0$ and $\beta$ is bounded, fixed weights satisfy this
        inequality uniformly. Rescaling one block against another to absorb a triangular boundary coupling is a familiar device;
        compare Ref.~\cite{KRSW2009}.

        With unit weights, or with $S$ fixed in place of $S-r^{-1}\mathcal P$, the sign can fail. For example, fixing all raw
        right-movers with $|K|^2>V$ gives a boundary flux of the wrong sign. The identity $\zeta_S=r^{-1}\zeta_{\mathcal P}$ shows that the
        outgoing level-2 block absorbs the term, and $b$ is linear in $\mathbf w$.

For part (i), the reduced system is quasilinear symmetric hyperbolic with respect to $t$ (Theorem~\ref{res:nonlinear}, with
        $\mathbf M_{\boldsymbol\mu}$), and $b$ is linear, non-characteristic and strictly dissipative. The theory of quasilinear symmetric hyperbolic
        initial-boundary value problems with such boundary conditions then gives local existence, uniqueness and the $H^s$
        estimate, with bulk and boundary sources; see Ref.~\cite{BenzoniSerre2007} and, for the Cauchy problem, Ref.~\cite{Kato1975}.
        Only the algebraic state space enters: the differential reduction constraints play no role in (i).

For part (ii), the constraint system of Sec.~\ref{sec:nlconstraints} is symmetric hyperbolic with block weights, and
        it has zero initial values.

Where $V>0$, the incoming constraint quantities are the right-moving ones. The tangential relations make $C^K$,
                $C^T$, $C^\Upsilon$, $C^{\mathcal K}$, $C^{\mathcal Q}$, $C^{\mathcal T}$ and $Z^K$ vanish on $r=r_0$. The radial rows give $C^\Pi=0$
                and $C^Q=-2r^2C^T$.

The remaining incoming constraint is $C^S$. On $r=r_0$, the transcribed \eqref{eq:nlK} and $S=r^{-1}\mathcal P$ give
                $C^S=S-\partial_rK=r^{-1}(\mathcal P-\mathring D\Pi)=r^{-1}C^{\mathcal P}$. This equals $r^{-1}\tilde C^{\mathcal P}$ there, since
                $C^K=0$. An incoming constraint of the radial block is thus a bounded multiple of an outgoing one of the level-2
                block. With the same choice of weights, this is dissipative for the constraint system.

Where $V<0$, all constraint quantities on the boundary vanish by hypothesis.
        The energy estimate gives $\mathbf C\equiv0$. With the supplementary equations on $r=r_0$, the Einstein equations follow as
        before.
Prescribing $S$ freely would not preserve the constraints, because $C^S$ would not vanish on the boundary: $S$ is $\partial_rK$, and on
$r=r_0$ the $K$-row fixes it in terms of the outgoing field $\mathcal P$. \hfill$\square$

\subsection{Existence from cone and worldtube data}\label{sec:charproblem}

We take the data on $\mathcal N$ and $\mathcal B$ as in Sec.~\ref{sec:worldtube-data}. The timelike case has $V>0$ at the worldtube. The same existence argument applies when the inner boundary has $V<0$, with the full set of incoming fields in \eqref{eq:bop}. In either case we require $|V|\ge v_*>0$ on the part of the boundary considered.
$\mathcal N$ is characteristic for the reduced system, since $\mathbf C^u$ in \eqref{eq:Cmu} is singular. The same holds for $\mathbf A^u$ by \eqref{eq:AT}. So
Theorem~\ref{res:spacelike} does not apply directly. We reduce to it, following the strategy Rendall used for the Einstein equations in harmonic
gauge~\cite{Rendall1990}. Throughout, ``smooth'' means $C^\infty$, and data are \emph{compatible} if all $u$- and $r$-derivatives at
the corner $\mathcal N\cap\mathcal B$ that the equations determine in two ways agree.

\paperresult{Theorem}{res:characteristic}{ (existence for characteristic data)} Let $V\ne0$ on the corner sphere. Let smooth data on $\mathcal N$ and
$\mathcal B$ be compatible and satisfy the reduction constraints as described above.
\begin{enumerate}
  \item \emph{(Linear.)} For the linearised system about a smooth background, there is a unique smooth solution on every region
        $\mathcal V = \{u\ge u_0,\ r\ge r_0,\ t\le t_1\}$ on which some $\lambda > \max(0,V/2r)$ exists and $|V|\ge v_*>0$ on
        $\mathcal B\cap\overline{\mathcal V}$.
  \item \emph{(Nonlinear.)} There is a neighbourhood $\mathcal U$ of the corner sphere $\mathcal N\cap\mathcal B$ such that the quasilinear system
        has a unique smooth solution on $\mathcal U\cap\{u\ge u_0, r\ge r_0\}$, with $|V|\ge v_*>0$ on $\mathcal U\cap\mathcal B$.
\end{enumerate}
In both cases the solution attains the data. If the supplementary equations hold on the worldtube for the resulting metric, the solution solves the (linearised) Einstein equations in Bondi gauge.

The main step is to determine the transverse derivatives on the initial cone from the data. The radial hierarchy gives these derivatives successively, as shown in Lemma~\ref{res:jets}. We use them to construct a smooth extension below the cone that satisfies the equations to all orders on it. We then solve a spacelike initial-boundary problem with sources chosen to reproduce the extension below the cone and to vanish in the region of interest above it. The energy estimate identifies the two solutions below the cone and ensures that the solution above it takes the prescribed data. The homogeneous equations for the reduction constraints then give the four main Bondi--Sachs equations. Appendix~\ref{app:cone-existence} gives the proof.

An ingoing null hypersurface can also serve as an outer boundary. For its outward conormal $\nu$, the flux is $j^\mu\nu_\mu=j^u\nu_u+j^r\nu_r+j^A\nu_A$, with $j^\mu$ from \eqref{eq:current}. The angular term contributes when the cap has angular dependence. The symmetrised principal matrix is positive on the timelike conormals in the component containing ${\rm d}t$. It is positive at ${\rm d}t$ and has no zero eigenvalue in that component by the characteristic calculation in Sec.~\ref{sec:symmetric}. The outward conormal of a future null cap is a limit of such conormals, so its flux is nonnegative.
\section{Discussion}
\label{sec:discussion}

The main result is an energy estimate for characteristic evolution in Bondi--Sachs gauge on general four-dimensional vacuum backgrounds. The obstruction in the usual formulation arises when a radial equation contains an angular derivative of a field transported in the same direction. Introducing selected second derivatives as variables removes that coupling, but their equations then involve the angular variation of the null transport. Evolving the second radial derivative of the angular metric is what allows the differentiated equations to close. The resulting system has a positive energy on spacelike slices, with an undifferentiated cone flux determined by the initial angular metric and its derivatives.

For the timelike worldtube, the estimate uses the prescribed metric traces and the condition \eqref{eq:tubes}. The latter ties an incoming derivative to one determined by the interior evolution. Its role in the estimate is the same as its role in constraint propagation. It allows the incoming flux of the radial derivative to be controlled by an outgoing angular derivative. The supplementary Einstein equations are a further restriction on the evolved metric at the tube. In applications where the tube is supplied by another evolution, that condition can be assessed using the geometry on the two sides of the tube.

The norm provides a concrete way to compare characteristic evolutions in this gauge. For example, in the Schwarzschild limit the angular derivatives used here can be estimated from the divergences and curls in Gundlach's norm on each cut. The radial derivative $R$ remains an independent part of our estimate on the initial cone. This distinguishes the regularity required of the initial data from the larger number of fields used to write the local evolution system.

A cone with a regular vertex has a different inner boundary. In that case the worldtube is absent and the radial weights in the energy have to account for the shrinking area of the cuts. We will treat evolution from a cone with a regular vertex in a forthcoming paper.

\begin{acknowledgments}
J.~E.~S.\ acknowledges partial support from STFC consolidated grant UKRI4224 and from Hughes Hall, Cambridge. The author acknowledges OpenAI for providing access to ChatGPT through the ChatGPT for Academic Researchers programme. ChatGPT was used to audit the manuscript, help check calculations and arguments, and revise the draft. The author takes responsibility for the results and arguments presented in the paper. I am grateful to Oscar Dias for reading an earlier version of this manuscript and suggesting improvements.
\end{acknowledgments}

\appendix
\section{Linearisation about an arbitrary background}
\label{sec:linearisation}

\subsection{Variation of the radial and evolution equations}

We now perturb an arbitrary metric of the form \eqref{eq:metric} (not necessarily a solution),
\begin{equation}
  \begin{aligned}
  \beta&\to\beta+\tilde\beta,& V&\to V+\tilde V,\\
  U^A&\to U^A+\tilde U^A,& h_{AB}&\to h_{AB}+\tilde h_{AB},
  \end{aligned}
\end{equation}
We denote a first variation by $\delta$, so that $\delta h_{AB}=\tilde h_{AB}$, $\delta\beta=\tilde\beta$, $\delta U^A=\tilde U^A$ and $\delta V=\tilde V$. Covariant derivatives, index raising and traces below use the background $h_{AB}$. In particular, $\tilde h^{AB}=h^{AC}h^{BD}\tilde h_{CD}$. We use the following abbreviations

\begin{equation}
  \begin{aligned}
  X_A&\equiv h_{AB}\,\partial_r U^B,&
  W^A&\equiv\partial_r(r^2U^A),\\
  \Omega_{AB}&\equiv D_AU_B-D_BU_A.
  \end{aligned}
\end{equation}
Both $\sigma_{AB}$ and the perturbation $\tilde h_{AB}$ are trace-free, by \eqref{eq:det}.

\paragraph{Elementary variations.} For a 2-dimensional metric with fixed determinant,

\begin{align}
  \delta h^{AB}&=-\tilde h^{AB}, \label{eq:dhinv}\\
  \delta\Gamma^E{}_{CA}
     &=\tfrac12\,h^{EF}\left(D_C\tilde h_{FA}+D_A\tilde h_{FC}
         -D_F\tilde h_{CA}\right),\notag\\
  \delta\Gamma^A{}_{AC}&=0,\qquad
     h^{CA}\delta\Gamma^E{}_{CA}=D_C\tilde h^{EC},\label{eq:dGamma}\\
  \delta\mathcal R&=D^AD^B\tilde h_{AB}-\tilde h^{AB}\mathcal R_{AB}
       -D^2\big(h^{AB}\tilde h_{AB}\big)\notag\\
     &=D^AD^B\tilde h_{AB}. \label{eq:dR}
\end{align}
The last equality uses the trace-freeness of $\tilde h_{AB}$ and $\mathcal R_{AB} = \tfrac12\mathcal R h_{AB}$, which holds in two
dimensions. Two further two-dimensional facts are used repeatedly. For trace-free symmetric $Y_{AB}$ and $Z_{AB}$,
\begin{equation}
  Y_A{}^C Z_{CB}+Z_A{}^C Y_{CB}=h_{AB}\,Y^{CD}Z_{CD},
  \label{eq:2Did}
\end{equation}
so that, in particular, $\tilde h^{EF}\sigma_E{}^C\sigma_{FC} = \tfrac12|\sigma|^2\, h^{EF}\tilde h_{EF} = 0$. Also,
$\Omega_{AB} = \partial_AU_B - \partial_BU_A$ involves no Christoffel symbols, so
$\delta\Omega_{CB} = D_C\delta U_B - D_B\delta U_C$ with $\delta U_B = \tilde h_{BE}U^E + h_{BE}\tilde U^E$.

\paragraph{Linearised $\beta$-equation.} Varying \eqref{eq:beta} and using \eqref{eq:dhinv} and \eqref{eq:2Did},
\begin{equation}
  \delta E_{rr} = \frac4r\,\partial_r\tilde\beta - \frac12\,\sigma^{AB}\,\partial_r\tilde h_{AB}.
  \label{eq:lbeta}
\end{equation}
The term $-\tfrac12\delta h^{AC}h^{BD}\sigma_{AB}\sigma_{CD}$ vanishes by \eqref{eq:2Did}.

\paragraph{Linearised $U$-equation.}
Varying the angular divergence in \eqref{eq:U} gives
\begin{align*}
  \delta(h^{BC}D_C\sigma_{AB})={}&D^B\partial_r\tilde h_{AB}-\tilde h^{BC}D_C\sigma_{AB}\\
    &-h^{BC}(\delta\Gamma^E{}_{CA}\sigma_{EB}+\delta\Gamma^E{}_{CB}\sigma_{AE}).
\end{align*}
The first and third terms of $\delta\Gamma$ in \eqref{eq:dGamma} cancel under the symmetric contraction with the shear.
This gives $h^{BC}\delta\Gamma^E{}_{CA}\sigma_{EB}=\tfrac12\sigma^{EB}D_A\tilde h_{EB}$. Hence
\begin{widetext}
\begin{align}
  2r^2\,\delta E_{rA} ={}& \partial_r\!\left[r^4e^{-2\beta}\left(h_{AB}\,\partial_r\tilde U^B + \tilde h_{AB}\,\partial_rU^B
     - 2\tilde\beta\, h_{AB}\,\partial_rU^B\right)\right]
     - 2r^4\,\partial_r\!\left(\frac{D_A\tilde\beta}{r^2}\right) \nonumber\\
  & + r^2\left( D^B\partial_r\tilde h_{AB} - \tilde h^{BC}D_C\sigma_{AB} - \tfrac12\,\sigma^{BC}D_A\tilde h_{BC}
     - \sigma_{AB}\,D_C\tilde h^{BC}\right).
  \label{eq:lU}
\end{align}

\paragraph{Linearised $V$-equation.} Varying \eqref{eq:V} with \eqref{eq:dhinv}--\eqref{eq:dR}; $\delta\Gamma^A{}_{AC}=0$ removes
the connection variation from the divergence term:
\begin{align}
  -\delta\big(h^{AB}E_{AB}\big) ={}& 2e^{-2\beta}\left(\partial_r\tilde V - 2\tilde\beta\,\partial_rV\right) - D^AD^B\tilde h_{AB} \nonumber\\
  & + 2\left[ D^2\tilde\beta + 2D^A\beta\,D_A\tilde\beta - \tilde h^{AB}\big(D_AD_B\beta + D_A\beta D_B\beta\big)
       - D_B\tilde h^{AB}\,D_A\beta\right] \nonumber\\
  & - \frac{e^{-2\beta}}{r^2}\left[ D_A\partial_r(r^4\tilde U^A) - 2\tilde\beta\, D_A\partial_r(r^4U^A)\right] \nonumber\\
  & + \frac{r^4e^{-4\beta}}{2}\left(\tilde h_{AB}\partial_rU^A\partial_rU^B + 2X_A\,\partial_r\tilde U^A - 4\tilde\beta\, X_A\partial_rU^A\right).
  \label{eq:lV}
\end{align}
\end{widetext}
Here $-\delta(h^{AB}E_{AB}) = \tilde h^{AB}E_{AB} - h^{AB}\delta E_{AB}$; the first term vanishes on a background solution.

\paragraph{Linearised evolution equation.} Write $\mathcal E_{AB} = \sum_{i=1}^{8}\mathcal T^{(i)}_{AB}$ for the eight terms of
\eqref{eq:evE}, in order. Their variations are
\begin{widetext}
\begin{align}
  \delta\mathcal T^{(1)}_{AB} &= r\,\partial_r\!\left(r\,\partial_u\tilde h_{AB}\right),\\
  \delta\mathcal T^{(2)}_{AB} &= -\tfrac12\,\partial_r\!\left(r\tilde V\sigma_{AB} + rV\partial_r\tilde h_{AB}\right),\\
  \delta\mathcal T^{(3)}_{AB} &= -2\left[\tilde\beta\, e^{\beta}D_AD_Be^{\beta} + e^{\beta}D_AD_B(\tilde\beta e^{\beta})
      - e^{\beta}\,\delta\Gamma^C{}_{AB}\,D_Ce^{\beta}\right],\\
  \delta\mathcal T^{(4)}_{AB} &= \tilde h_{CA}D_BW^C + h_{CA}\left(D_B\tilde W^C + \delta\Gamma^C{}_{BE}W^E\right),
      \qquad \tilde W^C = \partial_r(r^2\tilde U^C),\\
  \delta\mathcal T^{(5)}_{AB} &= -\tfrac12\, r^4e^{-2\beta}\left(\tilde X_AX_B + X_A\tilde X_B - 2\tilde\beta\, X_AX_B\right),
      \qquad \tilde X_A = \tilde h_{AB}\partial_rU^B + h_{AB}\partial_r\tilde U^B,\\
  \delta\mathcal T^{(6)}_{AB} &= \tfrac{r^2}{2}\left(\partial_r\tilde h_{AB}\,D_CU^C + \sigma_{AB}\,D_C\tilde U^C\right),\\
  \delta\mathcal T^{(7)}_{AB} &= r^2\left[\tilde U^C D_C\sigma_{AB} + U^C\left(D_C\partial_r\tilde h_{AB}
      - \delta\Gamma^E{}_{CA}\sigma_{EB} - \delta\Gamma^E{}_{CB}\sigma_{AE}\right)\right],\\
  \delta\mathcal T^{(8)}_{AB} &= -r^2\left(\partial_r\tilde h_{AD}\,\Omega^D{}_B - \sigma_{AD}\tilde h^{CD}\Omega_{CB}
      + \sigma_{AD}\,h^{CD}\delta\Omega_{CB}\right).
\end{align}
\end{widetext}
Finally, the trace-free projector itself varies:
\[
  \begin{aligned}
  \delta(Y_{\langle AB\rangle})={}&(\delta Y)_{\langle AB\rangle}\\
     &-\tfrac12\tilde h_{AB}\,h^{CD}Y_{(CD)}+\tfrac12 h_{AB}\,\tilde h^{CD}Y_{(CD)}.
  \end{aligned}
\]
The linearised evolution equation is therefore
\begin{equation}
  \begin{aligned}
  \delta\!\left(e^{2\beta}E_{\langle AB\rangle}\right)={}&\Big(\sum_i\delta\mathcal T^{(i)}\Big)_{\langle AB\rangle}\\
     &-\tfrac12\tilde h_{AB}\,h^{CD}\mathcal E_{(CD)}+\tfrac12 h_{AB}\,\tilde h^{CD}\mathcal E_{(CD)}.
  \end{aligned}
  \label{eq:lev}
\end{equation}
On a background solution $\mathcal E_{(CD)} = \tfrac12 h_{CD}\,h^{EF}\mathcal E_{EF}$ is pure trace, and since $\tilde h^{CD}h_{CD}=0$
the last two terms reduce to $-\tfrac12\tilde h_{AB}\,h^{CD}\mathcal E_{CD}$. This is a zeroth-order term in $\tilde h_{AB}$, irrelevant
for the principal part.

All four linearised identities \eqref{eq:lbeta}, \eqref{eq:lU}, \eqref{eq:lV}, \eqref{eq:lev} hold for arbitrary
(off-shell) backgrounds and perturbations.
\subsection{Transport equation for \texorpdfstring{$P$}{P}}
\label{app:Ptransport}

From $P_{AB} = r\partial_r\tilde h_{AB} + \tilde h_{AB}$ and the definition \eqref{eq:Xi},
\begin{equation}
  \tfrac r2\,\Xi P_{AB} = r\,\partial_uP_{AB} - \tfrac V2\,\partial_rP_{AB} + r\,U^CD_CP_{AB}.
\end{equation}
The terms with two derivatives of $\tilde h_{AB}$ can be read from the variations above. The first term is $\delta\mathcal T^{(1)}=r\,\partial_uP_{AB}$. The radial contribution in $\delta\mathcal T^{(2)}$ is $-\tfrac12\partial_r\big[V(P_{AB}-\tilde h_{AB})\big]$. The angular contribution in $\delta\mathcal T^{(7)}$ is
\begin{align*}
 r^2U^CD_C\partial_r\tilde h_{AB}
 &=rU^CD_CP_{AB}-rU^CK_{CAB}.
\end{align*}
Together they are exactly $\tfrac r2\Xi P_{AB}$ plus terms with fewer derivatives. Precisely,
\begin{equation}
  \tfrac r2\,\Xi P_{AB} = \sum_{i=1}^{8}\delta\mathcal T^{(i)}_{AB} - N_{AB},
  \label{eq:XiP}
\end{equation}
\begin{align}
  N_{AB}={}&-\tfrac12\,\partial_r(r\tilde V\sigma_{AB})
     -\tfrac12(\partial_rV)P_{AB}\notag\\
   &+\tfrac12\,\partial_r(V\tilde h_{AB})
     +r^2\tilde U^CD_C\sigma_{AB}-rU^CK_{CAB}\notag\\
   &-2r^2U^C\delta\Gamma^E{}_{C(A}\sigma_{B)E}
     +\sum_{i\in\{3,4,5,6,8\}}\delta\mathcal T^{(i)}_{AB}.
  \label{eq:N}
\end{align}
Every term in $N_{AB}$ is algebraic in the evolved variables or contains a first angular derivative of a level-1 right-mover. The radial equations give $\partial_r\tilde V$, $\partial_r\tilde h$ and $\partial_r\tilde U$, with level-2 variables used in the equation for $\partial_r\tilde V$. Equation~\eqref{eq:dGamma} expresses $\delta\Gamma$ in terms of $K$.

In $\delta\mathcal T^{(3)}$, the derivative term is $e^\beta D_AD_B(\tilde\beta e^\beta)$, which gives $e^{2\beta}D_AT_B$ plus terms in $T$ and $\tilde\beta$. The term $D_B\partial_r(r^2\tilde U^C)$ in $\delta\mathcal T^{(4)}$ gives $D_BQ_C$, $D_BT_C$, $K$ and $\Upsilon$ through \eqref{eq:rU}. The remaining terms are algebraic. In $\delta\mathcal T^{(5)}$ we use the expression for $\partial_r\tilde U$ from \eqref{eq:rU}. The terms in $\delta\mathcal T^{(6)}$ involve $\partial_r\tilde h$ and $\Upsilon^C{}_C$, and those in $\delta\mathcal T^{(8)}$ involve $\partial_r\tilde h$ and $\delta\Omega$, which is linear in $K$ and $\Upsilon$.
Taking the trace-free part, and using the linearised evolution equation \eqref{eq:lev}, gives the transport equation
\begin{align}
  \tfrac r2\,\big(\Xi P\big)_{\langle AB\rangle}
    ={}&-N_{\langle AB\rangle}+\tfrac12\tilde h_{AB}\,h^{CD}\mathcal E_{(CD)}\notag\\
       &-\tfrac12 h_{AB}\,\tilde h^{CD}\mathcal E_{(CD)}
         +\delta\big(e^{2\beta}E_{\langle AB\rangle}\big).
  \label{eq:Ptransport}
\end{align}
The difference between $(\Xi P)_{\langle AB\rangle}$ and $\Xi(P_{\langle AB\rangle})$ is algebraic, since $\Xi h_{AB}$ is a
background quantity.

\paragraph{Angular derivatives and algebraic terms.}

Denote by $\mathfrak F_{AB}$ the right-hand side of \eqref{eq:Ptransport}. We collect its terms that contain first
derivatives of level-1 variables, level-2 variables, $\tilde V$ or $\Upsilon$.

\paragraph{From $\delta\mathcal T^{(3)}+\delta\mathcal T^{(4)}$.}
The derivative of $T$ in $\delta\mathcal T^{(3)}$ is $-2e^{2\beta}D_AT_B$. For $\delta\mathcal T^{(4)}$, write $\tilde W^C=2r\tilde U^C+r^2\partial_r\tilde U^C$ and substitute \eqref{eq:rU}. This gives
\[
  \begin{aligned}
  h_{CA}D_B\tilde W^C={}&\frac{e^{2\beta}}{r^2}\left(D_BQ_A+2r^2D_BT_A\right)\\
        &+2r\,\Upsilon_{AB}+(\text{algebraic}).
  \end{aligned}
\]
Under the projection $\langle AB\rangle$ the two $T$-terms cancel \emph{identically}: $-2D_AT_B + 2D_BT_A$ is antisymmetric.
No constraint is used. What remains is $(e^{2\beta}/r^2)\,D_{(B}Q_{A)}$.

\paragraph{From $\delta\mathcal T^{(2)}$.} The term $-\tfrac12\partial_r(r\tilde V\sigma_{AB})$ gives $-\tfrac12\partial_r(r\sigma_{AB})\tilde V$ and
$-\tfrac r2\sigma_{AB}\partial_r\tilde V$. In the $V$-equation \eqref{eq:lV}, we replace $D^AD^B\tilde h_{AB}$ by $\mathcal K^{AB}{}_{AB}$ and $D^2\tilde\beta$ by $h^{AB}\mathcal T_{AB}$. Using the radial shift equation, the remaining term $D_A\partial_r(r^4\tilde U^A)$ is $e^{2\beta}\big(\mathcal Q^A{}_A+2r^2\mathcal T^A{}_A\big)$ up to algebraic terms.
The two $\mathcal T$-traces cancel. On solutions of the linearised equations this gives
\begin{equation}
  \partial_r\tilde V = \frac{e^{2\beta}}2\left(\mathcal K^{AB}{}_{AB} + \frac1{r^2}\,\mathcal Q^A{}_A\right)+\mathcal L_V,
  \label{eq:rVlev2}
\end{equation}
where $\mathcal L_V$ is linear in the fields at levels 0 and 1, with background-dependent coefficients. The two displayed level-2 fields enter without derivatives here. Differentiating this equation produces derivatives of those fields. Below, $\doteq$ omits terms algebraic in the reduced variables unless they are retained explicitly.

\paragraph{From $\delta\mathcal T^{(4)}$, $\delta\mathcal T^{(6)}$, $\delta\mathcal T^{(8)}$.} These are linear in $\Upsilon$, with
background coefficients. Denote their sum by $-\mathfrak f_{AB}(\Upsilon)$.

\paragraph{Result.} Since $\mathfrak F = -N_{\langle AB\rangle}+\ldots$,
\begin{align}
  \mathfrak F_{AB}\doteq{}&
    -\frac{e^{2\beta}}{r^2}\big[D_{(B}Q_{A)}\big]_{\langle AB\rangle}\notag\\
    &+\frac{re^{2\beta}}4\,\sigma_{AB}
      \left(\mathcal K^{CD}{}_{CD}+\frac1{r^2}\mathcal Q^C{}_C\right)\notag\\
    &+\tfrac12\big[\partial_r(r\sigma_{AB})\big]_{\langle AB\rangle}\tilde V
      +\mathfrak f_{AB}(\Upsilon).
  \label{eq:F1}
\end{align}
Here the coefficient of $\tilde V$ collects $\tfrac12\partial_r(r\sigma_{AB})$ from $\delta\mathcal T^{(2)}$, and explicitly
\begin{multline*}
  \mathfrak f_{AB}(\Upsilon)=-\Big[2r\,\Upsilon_{AB}
     -\tfrac{r^2}2\,\sigma_{AB}\Upsilon^C{}_C\\
     -r^2\sigma_A{}^C\big(\Upsilon_{BC}-\Upsilon_{CB}\big)\Big]_{\langle AB\rangle},
  \quad \Upsilon_{AB}\equiv h_{AC}\Upsilon^C{}_B .
\end{multline*}
The only true derivative left is the symmetric trace-free gradient of $Q$.

\section{The nonlinear reduction}
\label{sec:nlrows}

\paragraph{Conventions.}

We use the unit round reference metric of Sec.~\ref{sec:nonlinear}, for which $\mathrm{Ric}(q)_{AB}=q_{AB}$.
$\mathsf C^E{}_{AB}=\tfrac12h^{EF}(K_{AFB}+K_{BFA}-K_{FAB})$ is algebraic in $(h,K)$. Applied to a variable, $D_C$ is $\mathring D_C$ with the corresponding $\mathsf C$ term in each index. The term has a plus sign on an upper index and a minus sign on a lower index. It is a true derivative plus algebraic terms. Indices are moved with $h$, and $\langle AB\rangle$ is
        trace-free with respect to $h$.

We write $\mathcal W_A\equiv Q_A+2r^2T_A$, so that $r^4\partial_rU^A=e^{2\beta}h^{AB}\mathcal W_B$ on the constraint surface. With $X_{AB}=h_{AB}+\Pi_{AB}$ as in Sec.~\ref{sec:nonlinear},
        \[
          \tfrac r2\,\mathring\Xi X_{AB}= r\partial_uX_{AB}-\tfrac V2\partial_rX_{AB}+rU^C\mathring D_CX_{AB},
        \]
        with true derivatives of $h$ and $\Pi$.

The variables $\Pi$, $R$, $K$, $S$, $\mathcal P$ and $\mathcal K$ are symmetric in their last pair of
        indices. Their traces in that pair are fixed by $\det h=\det q$:
        \begin{equation}\label{eq:nltraces}
        \begin{gathered}
          h^{AB}\Pi_{AB}=0,\qquad h^{AB}K_{CAB}=0,\\
          h^{AB}R_{AB}=\tfrac1r\Pi^{AB}\Pi_{AB},\qquad h^{AB}S_{CAB}=\tfrac1r\Pi^{AB}K_{CAB},\\
          h^{AB}\mathcal P_{CAB}=K_C{}^{AB}\Pi_{AB},\\
          h^{AB}\mathcal K_{DCAB}=K_D{}^{AB}K_{CAB}.
        \end{gathered}
        \end{equation}
        The independent components are the trace-free parts, and each such row is imposed on its trace-free part. These relations are
        the nonlinear counterparts of the trace relations of Secs.~\ref{sec:reduction}--\ref{sec:level2}. Each holds identically
        when the variables take their defining values.

Each row below is an identity for every metric of the form \eqref{eq:metric}, with the variables replaced by their
        definitions, up to the Einstein terms stated with it.

\paragraph{Level 0.}
\begin{widetext}
\begin{gather}
  \partial_rh_{AB}=\tfrac1r\,\Pi_{AB},\qquad
  \partial_r\beta=\tfrac1{16r}\,\Pi^{AB}\Pi_{AB}\ \big[{}+\tfrac r4E_{rr}\big],\qquad
  \partial_rU^A=\tfrac{e^{2\beta}}{r^4}\,h^{AB}\mathcal W_B, \label{eq:nl0}\\
  \partial_rV=\tfrac12e^{2\beta}\mathcal R+e^{2\beta}h^{AB}\big(\mathsf C^E{}_{AB}T_E-T_AT_B\big)+2r\,\Upsilon^A{}_A\nonumber\\
  {}+\tfrac{e^{2\beta}}{2r^2}\Big[h^{AB}\mathcal Q_{AB}+\big(2T^B-K_A{}^{AB}\big)\mathcal W_B\Big]
  -\tfrac{e^{2\beta}}{4r^4}\mathcal W^A\mathcal W_A-\Lambda r^2e^{2\beta}, \label{eq:nlV}
\end{gather}
with the Einstein term $-\frac12e^{2\beta}h^{AB}E_{AB}$ in the last equation, and
\begin{equation}
  \mathcal R=h^{AB}q_{AB}+h^{AB}h^{CF}\mathcal K_{CAFB}-\tfrac12K^{CAB}K_{CAB}-\tfrac12K_C{}^{CF}\big(2K_{AF}{}^A-K_{FA}{}^A\big)
  -\mathsf C^C{}_{BE}\mathsf C^{EB}{}_C .
  \label{eq:nlR}
\end{equation}
\end{widetext}
(Here $K_C{}^{CF}=h^{CG}h^{FH}K_{CGH}$. The two $\mathcal T$-traces of the $V$-equation cancel exactly, as in \eqref{eq:rVlev2}. The level-2
variables enter only through $h^{AB}\mathcal Q_{AB}+r^2h^{AB}h^{CF}\mathcal K_{CAFB}=h^{CA}\mathfrak Q_{CA}$.)

\paragraph{Level 1, right-movers.}
\begin{align}
  \partial_rQ_A&=-8rT_A-r\,h^{BC}D_C\Pi_{AB}\ \big[{}+2r^2E_{rA}\big], \label{eq:nlQ}\\
  \partial_rT_A&=\tfrac1{8r}\,\Pi^{BC}D_A\Pi_{BC}\ \big[{}+\tfrac r4\partial_AE_{rr}\big], \label{eq:nlT}\\
  \partial_rK_{CAB}&=\tfrac1r\,\mathring D_C\Pi_{AB}, \label{eq:nlK}\\
  \partial_r\Upsilon^A{}_B&=\tfrac{e^{2\beta}}{r^4}\Big[\big(2T_Bh^{AE}-K_B{}^{AE}\big)\mathcal W_E\notag\\
    &\qquad+h^{AE}\big(\mathcal Q_{BE}+2r^2\mathcal T_{BE}\big)\Big]. \label{eq:nlUps}
\end{align}
In \eqref{eq:nlQ}--\eqref{eq:nlK} the derivatives of $\Pi$ are true derivatives, as in \eqref{eq:rQ}--\eqref{eq:rK}. They are modified
below.

\paragraph{The $\Pi$-row.} We use the combinations $\mathfrak q_A=Q_A+r^2h^{CE}K_{CAE}$ and $\mathfrak Q_{BA}=\mathcal Q_{BA}+r^2h^{CE}\mathcal K_{BCAE}$, as in the linear reduction. In this row $D_B\mathfrak q_A=D_BQ_A+r^2h^{CE}D_BK_{CAE}$ retains the derivatives of $Q$ and $K$. Then
\begin{equation}
  \begin{aligned}
  \tfrac r2\big(\mathring\Xi X\big)_{\langle AB\rangle}={}&\tfrac12e^{2\beta}h^{CE}D_CK_{EAB}\\
    &-\frac{e^{2\beta}}{r^2}\big[D_{(B}\mathfrak q_{A)}\big]_{\langle AB\rangle}+\mathfrak g_{AB}
  \end{aligned}
  \label{eq:nlPi}
\end{equation}
with Einstein terms $e^{2\beta}E_{\langle AB\rangle}-\frac14e^{2\beta}(h^{CD}E_{CD})\Pi_{AB}$. The term
\[
  \mathfrak g_{AB}=-\big[\mathfrak L_{AB}\big]_{\langle AB\rangle}+e^{2\beta}\big[h^{CE}\bar Z_{BCAE}\big]_{\langle AB\rangle}
\]
is algebraic, with
\begin{widetext}
\begin{align}
  \mathfrak L_{AB}={}&\Big(\frac V{2r}-\frac12\partial_rV\Big)\Pi_{AB}-rU^C\big(K_{CAB}+2\mathsf C^E{}_{CA}\Pi_{EB}\big) \nonumber\\
  &+2e^{2\beta}T_A\Big(\frac{Q_B}{r^2}+T_B\Big)+2r\,h_{CA}\big(\Upsilon^C{}_B+\mathsf C^C{}_{BE}U^E\big) \nonumber\\
  &-\frac{e^{2\beta}}{2r^4}\mathcal W_A\mathcal W_B+\frac r2\,\Pi_{AB}\Upsilon^C{}_C-r\,\Pi_A{}^C\big(D_CU_B-D_BU_C\big), \label{eq:nlL}\\
  \bar Z_{BCAE}={}&-\tfrac12\big(\mathring R^F{}_{ABC}h_{FE}+\mathring R^F{}_{EBC}h_{AF}\big) \nonumber\\
  &-\tfrac12\big(\mathsf C^F{}_{BA}K_{CFE}-\mathsf C^F{}_{CA}K_{BFE}+\mathsf C^F{}_{BE}K_{CAF}-\mathsf C^F{}_{CE}K_{BAF}\big). \label{eq:nlZ}
\end{align}
\end{widetext}
Here $\partial_rV$ is the right-hand side of \eqref{eq:nlV}, $D_CU_B=h_{BE}(\Upsilon^E{}_C+\mathsf C^E{}_{CF}U^F)$, and
$\mathring R_{FABC}=q_{FB}q_{AC}-q_{FC}q_{AB}$.

\emph{Derivation.} Write $\mathcal E_{AB}$ of \eqref{eq:evE} as $\frac r2\mathring\Xi X_{AB}+r^{-2}e^{2\beta}D_BQ_A+\mathfrak L_{AB}$. As in Sec.~\ref{sec:reduction}, the second derivatives of $\beta$ from $\mathcal T^{(3)}$ and $\mathcal T^{(4)}$ are antisymmetric in $(A,B)$ and disappear on projection. The terms $\mathcal T^{(2)}$ and $\mathcal T^{(7)}$ combine with $r\partial_uX$ to give $\frac r2\mathring\Xi X$.
Then substitute $D_BQ_A=D_B\mathfrak q_A-r^2h^{CE}D_BK_{CAE}$ and apply Lemma~\ref{res:laplacian} to the symmetric part of $D_BK_{CAE}$ in $(B,C)$. Finally,
replace the curl $D_{[B}K_{C]AE}$ by $\bar Z_{BCAE}$, its value when $K=\mathring Dh$; this is operation (iii).
\eqref{eq:nlPi} is the nonlinear form of \eqref{eq:Pfinal}.

\paragraph{Derived rows.} The radial pair and level 2 are obtained from \eqref{eq:nlQ}--\eqref{eq:nlPi} by the rules of
Sec.~\ref{sec:level2}, with $D$ (the connection of $h$) in place of the background connection.

The equation for $R$ is $r\partial_r\big[r^{-1}\cdot\eqref{eq:nlPi}\big]$, that is, $\partial_r$ of \eqref{eq:nlPi} minus $r^{-1}$ times
        \eqref{eq:nlPi}. Subtracting the parent row removes the term $[\partial_uX]_{\langle AB\rangle}$ that $\partial_r$ produces from the
        factor $r$ in $r\partial_uX$; the linear $R$-row is formed in the same way (Sec.~\ref{sec:level2}). In undifferentiated positions, use $R$ for $\partial_r\Pi$ and $\Pi/r$ for $\partial_rh$. Inside $D_CK$, the replacement $\partial_rK\to S$ gives the true derivative $D_CS$. The remaining $D_CK$ and $D_B\mathfrak q$, including those of $r^{-1}\cdot\eqref{eq:nlPi}$, are replaced by $\mathcal K$ and $\mathfrak Q$. For the other radial derivatives we use the corresponding equations with $\mathring D\Pi\to\mathcal P$.

For $\partial_r\mathfrak q$, use \eqref{eq:nlQ} and \eqref{eq:nlK}. The true derivatives of $\Pi$ cancel. The
                remaining algebraic expression is differentiated, and its first derivatives are replaced by the level-1 and level-2
                variables. Likewise $\partial_r(h^{CA}\mathfrak Q_{CA})$ contains no derivative of $\mathcal P$, so $\partial_r\mathfrak g$ is algebraic.

In every direction $\mu$, $r\partial_r$ applied to \eqref{eq:dhterm} gives
        $r\partial_\mu R_{AB}+\partial_\mu\Pi_{AB}-\tfrac12h_{AB}\Pi^{CD}\partial_\mu\Pi_{CD}-\tfrac r2\partial_r\big(h_{AB}\Pi^{CD}\big)\partial_\mu h_{CD}$,
        which is $r\partial_\mu$ of the $R$-entry of \eqref{eq:Tmap} with the coefficients frozen. Writing $\partial_\mu\zeta_R$ for this expression, the principal part is
        \[
          r\,\partial_u\zeta_R-\tfrac V2\,\partial_r\zeta_R+rU^C\mathring D_C\zeta_R\doteq\tfrac12e^{2\beta}h^{CE}D_CS_{EAB},
        \]
        the nonlinear form of \eqref{eq:XiR}.

The nonlinear form of \eqref{eq:rS} is
        \[
          \begin{aligned}
          \partial_rS_{CAB}={}&\frac1r\big[\mathring D_C(R+\tfrac1r\Pi)_{AB}-S_{CAB}\big]\\
             &-\frac1{r^2}\mathcal P_{CAB}.
          \end{aligned}
        \]
        Here the derivatives of $R$ and $\Pi$ are retained. The equation is exact when the constraints hold.

At the second-derivative level we obtain the equations for $\mathcal Q$, $\mathcal T$ and $\mathcal K$ by applying $D$ to \eqref{eq:nlQ}, \eqref{eq:nlT} and \eqref{eq:nlK}, respectively, with $D_DD_C\Pi$ replaced by the derivative $D_D\mathcal P_C$. In particular, $\partial_r\mathcal K_{DCAB}\doteq\frac1rD_D\mathcal P_{CAB}$.

For $\mathcal P$ we apply $D_D$ to \eqref{eq:nlPi}, with $D_DD^CK\to D^C\mathcal K_{CD}$ (Lemma~\ref{res:slots}) and $D_DD_B\mathfrak q_A\to D_D\mathfrak Q_{BA}$.
                The variables $\mathfrak Q$, $V$ and $\Upsilon$ keep true derivatives in $D_D\mathfrak g$. In the transport term,
                $D_D\mathring D_CX\to\mathring D_C(\mathcal P_D+K_D)$, so that the advection is $U^C\mathring D_C\mathcal P_D$.

Lemma~\ref{res:slots} and this advection term exchange two covariant derivatives. The commutators give algebraic curvature terms,
\begin{widetext}
                \[
                  \tfrac12e^{2\beta}h^{CE}\big\{\mathring D_C[\mathring D_E,\mathring D_D]h-[\mathring D_D,\mathring D_C]K_E\big\}_{AB}
                  \quad\text{and}\quad rU^C\big\{[\mathring D_D,\mathring D_C]X\big\}_{AB},
                \]
\end{widetext}
                with $\mathring Dh\to K$. They are kept in the row. Then the $\mathcal P$-row differs from $D_D$\eqref{eq:nlPi} by
                constraint terms only. Without them, the constraint system of Sec.~\ref{sec:nlconstraints} would acquire
                inhomogeneous terms.

Where $D_D$ falls on the coefficients of $\tfrac r2\mathring\Xi X$, it gives
                \[
                  -\tfrac12(\mathring D_DV)[\partial_rX]_{\langle AB\rangle}\quad\text{and}\quad r(\mathring D_DU^C)[\mathring D_CX]_{\langle AB\rangle}.
                \]
                The second is algebraic. In the first, $[\partial_rX]_{\langle AB\rangle}$ is undifferentiated and is replaced by
                $[R+\Pi/r]_{\langle AB\rangle}$, so that the row stays quasilinear. The true derivative $\mathring D_DV$ thus has the coefficient
                \[
                  \frac{\partial\mathfrak g_{AB}}{\partial V}+\tfrac12[\partial_rX]_{\langle AB\rangle}=\tfrac12[R]_{\langle AB\rangle}
                \]
                on the right-hand side, since $\partial\mathfrak g/\partial V=-\Pi/2r$. This is the coefficient $\tfrac12[\partial_r(r\sigma)]_{\langle AB\rangle}$ of $\tilde V$ in \eqref{eq:F1}.
                Similarly, $\mathfrak g$ depends on $\mathcal Q$ and $\mathcal K$ only through $h^{CA}\mathfrak Q_{CA}$, with coefficient
                $\tfrac{e^{2\beta}}{4r^2}\Pi_{AB}$, and its $\Upsilon$-dependence gives the linear term $\mathfrak f_{AB}(\Upsilon)$ in Eq.~\eqref{eq:F1}.

The $u$-part is $r\,D_D[\partial_uX]_{\langle AB\rangle}$, with $D_D\partial_u\Pi\to\partial_u\mathcal P_D$ and $D_D\partial_uh\to\partial_uK_D$:
\begin{widetext}
                \[
                  \begin{aligned}
                  r\Big\{&\partial_u\mathcal P_{DAB}+\partial_uK_{DAB}-\tfrac12h_{AB}\Pi^{EF}\partial_uK_{DEF}-\tfrac12\mathring D_D\big(h_{AB}\Pi^{EF}\big)\partial_uh_{EF}\\
                  &-\mathsf C^E{}_{DA}[\partial_uX]_{\langle EB\rangle}-\mathsf C^E{}_{DB}[\partial_uX]_{\langle AE\rangle}\Big\},
                  \end{aligned}
                \]
\end{widetext}
                which is $r\partial_u$ of the $\mathcal P$-entry of \eqref{eq:Tmap} with the coefficients frozen.
\paragraph{Two further rules.} They complete the definition of the derived rows.

Where the new derivative falls on a coefficient, the true derivative that the
        coefficient multiplies is no longer differentiated. It is then replaced by its variable: $\partial_r\Pi\to R$,
        $\partial_rh\to\Pi/r$, $\partial_rK\to S$, $\mathring D\Pi\to\mathcal P$, $\mathring Dh\to K$, $\mathring DK\to\mathcal K$, $D\mathfrak q\to\mathfrak Q$. In the $\mathcal P$-equation, for example, $(\mathring D_DV)[\partial_rX]$ becomes $(\mathring D_DV)[R+\Pi/r]$, and $(\mathring D_DU^C)\mathring D_CX$ becomes $(\mathring D_DU^C)(\mathcal P_C+K_C)$. The same replacements are made in $(\partial_rV)\partial_rX$ and $(\partial_rU^C)\mathring D_CX$ in the $R$-equation. In the term $r^{-1}\cdot$\eqref{eq:nlPi} of that equation we also replace $\partial_rX$, $D_CK$ and $D_B\mathfrak q$ by their variables.
        The one exception is the trace-free projector of $(\mathring\Xi X)_{\langle AB\rangle}$, which is differentiated together with the true
        derivatives of $X$. This produces the form of \eqref{eq:dhterm}, in every direction.

The left-mover row $\mathcal P$ is formed with $D$, the connection of $h$. This supplies, in its
        transport part, the outer $\bar{\mathsf C}$-terms of the $\mathcal P$-entry of \eqref{eq:Tmap}. The right-mover rows $\mathcal Q$, $\mathcal T$,
        $\mathcal K$ are formed with $\mathring D$, and their radial left-hand sides are transcribed (see the Definition below). Forming them
        with $D$ as well would count the outer $\bar{\mathsf C}$-terms twice.
With these rules the nonlinear rows linearise to the linear rows, and \eqref{eq:AT} below holds on the whole state space.

\paragraph{The linearisation map.} Let $\bar{\mathbf w}$ be a state and $\delta\mathbf w$ a perturbation. The linear variables of
Secs.~\ref{sec:reduction}--\ref{sec:level2}, about the metric of $\bar{\mathbf w}$, are $\boldsymbol\zeta=\mathsf T(\bar{\mathbf w})\,\delta\mathbf w$. $\mathsf T$ is
unipotent and algebraic, with background coefficients:
\begin{widetext}
\begin{align}
  P_{\langle AB\rangle} &= \delta\Pi_{AB} + \tilde h_{AB} - \tfrac12\bar h_{AB}\,\bar\Pi^{EF}\tilde h_{EF}, \label{eq:Tmap}\\
  K_{CAB} &= \delta K_{CAB} - \bar{\mathsf C}^E{}_{CA}\,\tilde h_{EB} - \bar{\mathsf C}^E{}_{CB}\,\tilde h_{AE},\qquad
  \Upsilon^A{}_B = \delta\Upsilon^A{}_B + \bar{\mathsf C}^A{}_{BE}\tilde U^E, \nonumber\\
  R_{AB} &= \delta R_{AB}+\tfrac1r\delta\Pi_{AB}-\tfrac1{2r}\bar h_{AB}\bar\Pi^{EF}\delta\Pi_{EF}-\tfrac12\partial_r\big(\bar h_{AB}\bar\Pi^{EF}\big)\tilde h_{EF},\nonumber\\
  S_{CAB} &= \delta S_{CAB}-2(\partial_r\bar{\mathsf C}^E{}_{C(A})\tilde h_{B)E}-\tfrac2r\bar{\mathsf C}^E{}_{C(A}\,\delta\Pi_{B)E},\nonumber\\
  \mathcal P_{CAB} &= \bar D_C\big(P_{\langle AB\rangle}\big),\qquad \mathcal K_{DCAB}=\bar D_DK_{CAB},\nonumber\\
  \mathcal Q_{CA}&=\delta\mathcal Q_{CA}-\bar{\mathsf C}^E{}_{CA}\delta Q_E,\qquad
  \mathcal T_{CA}=\delta\mathcal T_{CA}-\bar{\mathsf C}^E{}_{CA}\delta T_E,\nonumber
\end{align}
\end{widetext}
with $\tilde h=\delta h$, $\tilde\beta=\delta\beta$, $\tilde U=\delta U$, $\tilde V=\delta V$, $Q=\delta Q$ and $T=\delta T$. In each case the left side denotes the linear variable. In the expressions for $\mathcal P$ and $\mathcal K$, expand the derivatives of $P_{\langle AB\rangle}$ and $K$ by the product rule. Here $\bar D$ is the connection of $\bar h$, and $\bar{\mathsf C}$ is its difference from $\mathring D$. Use the independent variations $\delta K_{CAB}$, $\delta\mathcal P_{CAB}$ and $\delta\mathcal K_{DCAB}$ for $\mathring D_C\tilde h_{AB}$, $\mathring D_C\delta\Pi_{AB}$ and $\mathring D_D\delta K_{CAB}$, respectively. This gives the algebraic entries of $\mathsf T$. At a general state, which need not be
induced by a metric, the coefficients are evaluated with the variables. That is, $\partial_r\bar h\to\bar\Pi/r$, $\partial_r\bar\Pi\to\bar R$,
$\partial_r\bar K\to\bar S$, $\mathring D\bar h\to\bar K$, $\mathring D\bar\Pi\to\bar{\mathcal P}$, $\mathring D\bar K\to\bar{\mathcal K}$ in $\partial_r\bar{\mathsf C}$,
$\partial_r(\bar h\bar\Pi)$, $\mathring D(\bar h\bar\Pi)$ and $\mathring D\bar{\mathsf C}$.

\paragraph{Definition (the nonlinear reduced system).} Each true derivative in the rows above corresponds to a true derivative
$\partial_\mu\zeta_Y$ ($\mu=r$ or angular) of a linear variable in the corresponding linear row. We transcribe it as $\partial_\mu$ applied to the
right-hand side of \eqref{eq:Tmap}, with the coefficients evaluated at the current state. The derived rows are formed from the rows \emph{before} transcription, and their true derivatives are then transcribed
in the same way, slot by slot: a composite slot such as $\mathring D_C(R+\Pi/r)$ in the $S$-row stands for $D_CR$ of the linear row
\eqref{eq:rS}, and is transcribed as $\mathring D_C$ of the $R$-entry of \eqref{eq:Tmap}, which already contains $\delta\Pi/r$. Thus, if the nonlinear row contains
$\partial_\mu\mathbf w_Y$, we add $\sum_jt_{Yj}(\mathbf w)\,(\partial_\mu\mathbf w_j-\mathbf v_{j\mu})$, where $t_{Yj}$ are the off-diagonal entries of $\mathsf T$ and
$\mathbf v_{j\mu}$ is the reduction variable standing for $\partial_\mu\mathbf w_j$. For $\mu=r$ and a right-mover with no such variable
($\beta$, $U$, $Q$, $T$), $\mathbf v_{jr}$ is the right-hand side of its row, with derivatives replaced by variables. The radial left-hand
sides of the right-mover rows are transcribed in the same way; for example, in \eqref{eq:nlK}, $\partial_rK_{CAB}$ becomes
$\partial_rK_{CAB}-\mathsf C^E{}_{CA}(\partial_rh_{EB}-\Pi_{EB}/r)-\mathsf C^E{}_{CB}(\partial_rh_{AE}-\Pi_{AE}/r)$. In the $\Pi$-row the transport $\mathring\Xi X$ is already of this
form, because $h^{AB}\partial_\mu h_{AB}=0$ gives $[\partial_\mu X]_{\langle AB\rangle}=\partial_\mu\Pi_{AB}+\partial_\mu h_{AB}-\tfrac12h_{AB}\Pi^{CD}\partial_\mu h_{CD}$
for every $\mu$, as in \eqref{eq:dhterm}. For example, in \eqref{eq:nlQ}--\eqref{eq:nlK} we replace $D_C\Pi_{AB}$ by
\begin{multline*}
 D_C\Pi_{AB}+\big(\mathring D_Ch_{AB}-K_{CAB}\big)\\
 -\tfrac12h_{AB}\Pi^{EF}\big(\mathring D_Ch_{EF}-K_{CEF}\big),
\end{multline*}
and in \eqref{eq:nlPi} we replace $D_CK_{EAB}$ by
\begin{multline*}
 D_CK_{EAB}-\mathsf C^F{}_{EA}\big(\mathring D_Ch_{FB}-K_{CFB}\big)\\
 -\mathsf C^F{}_{EB}\big(\mathring D_Ch_{AF}-K_{CAF}\big).
\end{multline*}
The added terms are therefore multiples of the constraint quantities listed in Sec.~\ref{sec:nlconstraints} and of other rows, and
they vanish when the constraints and the rows hold. $u$-derivatives need no transcription: no variable stands for a $u$-derivative, and \eqref{eq:dhterm} shows that the
projected $u$-derivatives already have this form.

The \emph{nonlinear reduced system} consists of the rows \eqref{eq:nl0}--\eqref{eq:nlPi}, the derived rows, and these terms. It is
first-order and quasilinear. When the reduction constraints vanish, its solutions satisfy the main Bondi--Sachs equations. They satisfy the full Einstein equations if the supplementary conditions hold on the worldtube.

\paperresult{Proposition}{res:pointwise}{ (the linear block form, pointwise)} Let $\bar{\mathbf w}$ be any state with $r>0$, not necessarily a solution.
Let $\mathbf A^\mu(\bar{\mathbf w})$ be the principal coefficients of the nonlinear reduced system. Let $\bar{\mathbf C}^\mu$ be those of
the linear reduction of Secs.~\ref{sec:reduction}--\ref{sec:level2}, with every background quantity evaluated at $\bar{\mathbf w}$ as for
\eqref{eq:Tmap}: $\sigma\to\bar\Pi/r$, $\partial_r(r\sigma)\to\bar R$, and so on. At states induced by a metric, this is the linear reduction
about that metric. Then
\begin{equation}
  \mathbf A^\mu(\bar{\mathbf w}) = \bar{\mathbf C}^\mu\,\mathsf T(\bar{\mathbf w}).
  \label{eq:AT}
\end{equation}

\emph{Proof.} The principal coefficients of a quasilinear system at $\bar{\mathbf w}$ are those of its linearisation at
        $\bar{\mathbf w}$. Linearisation commutes with $\partial_\mu$, with the algebraic operations, and with $D$ up to algebraic terms,
        since $\delta(D_CY_B)=\bar D_C\delta Y_B-\delta\mathsf C^E{}_{CB}\bar Y_E$ for a covector and $\delta\mathsf C$ is algebraic in $(\tilde h,\delta K)$.

The linearised hierarchy is the one used in Sec.~\ref{sec:linearisation}, and it holds off-shell. So each
        linearised nonlinear row is the corresponding linear row, derived by the same operations and the same replacement choices. The replacements are expressed in $\delta\mathbf w$ and can be written in terms of $\boldsymbol\zeta$ using the algebraic map $\mathsf T$. The derived equations use $\bar D$, as in the linear theory, since the difference between $D$ and $\bar D$ contributes only algebraic terms to the linearisation.

By the definition, a true derivative is transcribed exactly as $\partial_\mu$ of $\mathsf T\delta\mathbf w$, up to
        terms in which $\partial_\mu$ falls on the coefficients of $\mathsf T$; these are algebraic.

The $u$-derivatives agree by \eqref{eq:dhterm} and its $r$- and $D$-derivatives, displayed with the $R$- and
        $\mathcal P$-rows above. For the $R$-row this requires forming it as $r\partial_r\big[r^{-1}\cdot\eqref{eq:nlPi}\big]$: plain $\partial_r$ of
        \eqref{eq:nlPi} would leave the extra $u$-derivative $[\partial_uX]_{\langle AB\rangle}$, which the linear $R$-row does not contain.
Hence the principal parts of the two systems agree, which is \eqref{eq:AT}. \hfill$\square$

\emph{Checks.} We tested the identities on random jets of metrics of the form \eqref{eq:metric} with all Einstein components nonzero.

The tests included \eqref{eq:nl0}--\eqref{eq:nlPi} with their Einstein terms, \eqref{eq:nlR}, Lemma~\ref{res:laplacian} with \eqref{eq:nlZ}, the $S$-equation, and the trace relations \eqref{eq:nltraces}. We checked each entry of \eqref{eq:Tmap} against the corresponding linear variable computed directly from the linearised metric with the background connection.

To test the principal parts of the derived equations for $R$, $S$, $\mathcal P$, $\mathcal Q$, $\mathcal T$ and $\mathcal K$ in the nonlinear and linear systems, we used
        perturbations for which every variable and the linearised Einstein tensor with its first derivatives vanish at the point,
        so each row reduces there to its principal part. This includes the one-way couplings $\mathring D V$, $\mathring D\Upsilon$ and
        $\mathring D\mathfrak Q$ of the $\mathcal P$-equation.

We checked \eqref{eq:AT} for these couplings by comparing coefficients. We also compared the $u$-parts of the $\Pi$-, $R$- and
        $\mathcal P$-equations with $r\partial_u$ of the independently computed linear variables, using perturbations with arbitrary $u$-derivatives.

To test \eqref{eq:AT} for all fifteen equations across the state space, we used independent states with random values
        subject only to the trace relations. In particular $S\ne r^{-1}\mathcal P$ and $\mathcal K_{[DC]}$ is not given by curvature. The
        perturbations had arbitrary first derivatives. The nonlinear side was the fully transcribed system, and the linear side
        an independent implementation of the principal parts of Secs.~\ref{sec:reduction}--\ref{sec:symmetric}. The two rules above are
        needed: without either, the $R$-, $\mathcal P$-, $\mathcal Q$-, $\mathcal T$- or $\mathcal K$-equations fail.

For constraint propagation, we constructed formal solutions of the complete reduced system at a point to second order. In these solutions every
        row and its first derivatives vanish, the trace relations hold, and every constraint quantity (with $Z^K$) vanishes, with
        otherwise generic first derivatives. On these, \eqref{eq:cons1}--\eqref{eq:consS}, \eqref{eq:consK} and \eqref{eq:nlconsP}
        hold, for the fully transcribed system. In addition, on states induced by a metric the $\mathcal P$-, $\mathcal Q$-, $\mathcal T$- and $\mathcal K$-rows equal $D$ of
        their parent rows exactly. Both checks fail if the curvature terms above are dropped, if Lemma~\ref{res:slots} is not applied, or if
        $\partial_rD\mathfrak q$ in the $R$-row is not replaced as stated.
The ancillary archive contains the scripts for these pointwise checks. With random seed 37, the $\mathcal P$ constraint equation had an absolute residual of $5.3\times10^{-14}$. Omitting the term in $DC^K$ gave $1.2\times10^{-1}$ on the same data. The transformed tube relation $\zeta_S=r^{-1}\zeta_{\mathcal P}$ held to a relative residual of $1.3\times10^{-16}$. The comparisons using finite differences gave maximum relative discrepancies of $2.7\times10^{-9}$ for the change of variables and $1.4\times10^{-9}$ for the fifteen principal rows.
\section{Existence from characteristic data}\label{app:cone-existence}

\paperresult{Lemma}{res:jets}{ (the data determine all transverse derivatives)} Let smooth, compatible data be given on $\mathcal N$ and $\mathcal B$.
Then, for every $j\ge0$, the equations determine $\partial_u^j\mathbf w$ on $\mathcal N$ uniquely, as smooth functions of $(r,x^A)$. These
agree with the $u$-derivatives of the boundary data at the corner.

\emph{Proof.} We determine the derivatives in four groups. First comes $\Pi$, followed by $G_1=\{h,\beta,U,Q,T,K\}$, whose equations involve only $G_1$, $\Pi$ and derivatives of $\Pi$. We then determine $R$ and $\mathcal P$, followed by $G_2=\{V,\Upsilon,S,\mathcal Q,\mathcal T,\mathcal K\}$.
The nonlinear left-mover rows are not of the canonical form $\frac r2\Xi p=\ldots$ in the raw variables. By \eqref{eq:dhterm} the
$u$-part of the $\Pi$-row is $r(\partial_u\Pi+\partial_uh-\frac12h\,\Pi\cdot\partial_uh)$, which contains the transverse derivative of the
right-mover $h$. Similarly, the $u$-parts of the $R$- and $\mathcal P$-rows are $r\partial_u$ of the $R$- and $\mathcal P$-entries of
\eqref{eq:Tmap}, which contain $\partial_u\Pi$, $\partial_uh$ and $\partial_uK$. We therefore solve for the transverse jets in a coupled way,
by induction on $j$.

At order zero, $\Pi$, $R$, $\mathcal P$ are given on $\mathcal N$. The rows of $G_1$ and then of $G_2$ are ordinary differential
        equations along the generators of $\mathcal N$. Their right-hand sides involve only the given left-movers, the right-movers
        and derivatives tangent to $\mathcal N$. Integrate them from the boundary values at $r=r_0$, where $S|_{r_0}$ is given by
        \eqref{eq:Sbc}. The equations are nonlinear. For smooth data they are solvable near the corner sphere, and on all of
        $\mathcal N$ in the linear case.

For $j\ge1$, begin with the pair $(\Pi,h)$. Apply $\partial_u^{j-1}$ to the $\Pi$-row. Every term except the $u$-part involves
        only $u$-jets of order $\le j-1$ and their derivatives tangent to $\mathcal N$. Hence
        \begin{equation}\label{eq:jetPi}
          \partial_u^j\Pi_{AB}+\partial_u^jh_{AB}-\tfrac12h_{AB}\Pi^{CD}\partial_u^jh_{CD}=Y^{(j)}_{AB},
        \end{equation}
        with $Y^{(j)}$ known. Apply $\partial_u^j$ to the $h$-row $\partial_rh=\Pi/r$ and insert \eqref{eq:jetPi}:
        \[
          \begin{aligned}
          \partial_r\big(\partial_u^jh_{AB}\big)
             ={}&\frac1r\Big(Y^{(j)}_{AB}-\partial_u^jh_{AB}\\
              &+\tfrac12h_{AB}\Pi^{CD}\partial_u^jh_{CD}\Big)+(\text{known}).
          \end{aligned}
        \]
        This is a linear ordinary differential equation along each generator, with no angular derivative of the unknown.
        Integrate it from $\partial_u^jh|_{r_0}$, the $u$-derivative of the boundary data. Then \eqref{eq:jetPi} gives $\partial_u^j\Pi$.
        The trace parts are fixed by the $\partial_u^j$-derivatives of $\det h=\det q$ and $h^{AB}\Pi_{AB}=0$, which
        \eqref{eq:jetPi} respects.

With $\partial_u^j\Pi$ and $\partial_u^jh$ known, including their angular derivatives, the
        $\partial_u^j$-derivatives of the rows of $G_1$ form a linear system of ordinary differential equations along the generators for
        $\partial_u^jG_1$, with known sources. The transcription terms contain $\mathring D\partial_u^jh$, which is known. Integrate it
        from the boundary data.

We next find the derivatives of $R$ and $\mathcal P$. The $u$-part of the $R$-row is $r\partial_u$ of the $R$-entry of \eqref{eq:Tmap}. That
        entry involves only $R$, $\Pi$ and $h$, so $\partial_u^{j-1}$ of the $R$-row gives $\partial_u^jR$. Likewise the $u$-part of the
        $\mathcal P$-row is $r\partial_u$ of the $\mathcal P$-entry, which involves $\mathcal P$, $K$, $\Pi$ and $h$. With $\partial_u^jK$ known
        from $G_1$, it gives $\partial_u^j\mathcal P$. All other terms are of lower order or tangent to $\mathcal N$.

Finally, the rows of $G_2$ involve $R$, $\mathcal P$ and their angular derivatives, which are now known
        to order $j$. They form a linear system of ordinary differential equations for $\partial_u^jG_2$. Integrate it from the
        boundary data, with $\partial_u^jS|_{r_0}=r_0^{-1}\partial_u^j\mathcal P|_{r_0}$ from \eqref{eq:tubes} for the physical data.
No division by $V$ occurs, and every step is triangular. In particular, $\partial_u^jh$ is obtained from its own radial equation
before it enters any angular derivative. Compatibility makes the result agree with the boundary data at the corner to all
orders. In the linear theory, \eqref{eq:Tmap} reduces this to the previous ``left-movers first'' induction in the variables
$\boldsymbol\zeta$. $\square$

\subsection{Proof of Theorem~\ref{res:characteristic}}
We first give the local construction. The sign of $V$ on the inner boundary is fixed throughout the argument. A boundary that changes type requires a separate analysis.

\emph{Step 1. Extension below the cone.} Lemma~\ref{res:jets} gives all transverse derivatives of the state on $\mathcal N$ near the corner. Borel's lemma gives a smooth state $\tilde{\mathbf w}$ with these derivatives. We make the extension in independent components about a smooth admissible reference state on a fixed collar. Outside a smaller collar we cut off the deviation from the reference state in these coordinates. This preserves the positive angular metric, its determinant and the algebraic trace relations. Shrinking the collar if necessary keeps the range within the coordinate neighbourhood and $|V|$ bounded below on the tube.

Write $\mathsf E(\mathbf w)=\mathbf A^\mu(\mathbf w)\partial_\mu\mathbf w-\mathbf f(\mathbf w,r,x^A)$. All derivatives of $\mathsf E(\tilde{\mathbf w})$ vanish on the part of $\mathcal N$ where the transverse derivatives were prescribed. For sufficiently small $\varepsilon>0$, choose a radial cutoff $\psi$ supported there and equal to one for $r\le r_0+2\varepsilon$. Then
\[
  \mathbf F\equiv \mathsf E(\tilde{\mathbf w})\,\big[1 - \theta(u - u_0)\,\psi(r)\big]
\]
is smooth, with $\theta$ the Heaviside function, because $\mathsf E(\tilde{\mathbf w})$ is flat on $\mathcal N$ wherever $\psi\neq0$. Moreover $\mathbf F=0$
on $\{u\ge u_0,\ r\le r_0+2\varepsilon\}$.

We also need a temporary boundary source. Define $\mathbf g$ on $r=r_0$ by
\[
  \mathbf g=\begin{cases}
  b(\tilde{\mathbf w}),&u<u_0,\\
  \text{the physical boundary data},&u\ge u_0,
  \end{cases}
\]
where the physical $S$-component is zero for $V>0$ and equals $r_0^{-1}\mathcal P$ for $V<0$. By compatibility, the two pieces of $\mathbf g$ agree to all orders at $u=u_0$. For $u<u_0$ the extension solves $\mathsf E(\tilde{\mathbf w})=\mathbf F$ and $b(\tilde{\mathbf w})=\mathbf g$ by construction.

\emph{Step 2. A spacelike problem.} Choose $\lambda>\max(0,V/2r)$ on the collar and an auxiliary time $t_*<t_c$ close to the corner time $t_c$. For $r\ge r_0$ the slice $\Sigma_{t_*}$ lies below $\mathcal N$. Consider the forced problem
\[
  \mathsf E(\mathbf w)=\mathbf F,\qquad b(\mathbf w)=\mathbf g\ \text{ on }r=r_0,\qquad \mathbf w|_{\Sigma_{t_*}}=\tilde{\mathbf w}|_{\Sigma_{t_*}} .
\]
At the initial sphere on the tube, compatibility holds to all orders because $\tilde{\mathbf w}$ solves the forced equations below $\mathcal N$. Theorem~\ref{res:spacelike}(i) applies to these data. The smooth extension and sources on a fixed collar give uniform bounds for their norms as $t_*$ approaches $t_c$. The slice energy and the boundary estimate have uniform positive lower bounds there. The local existence time $T_{\rm loc}$ can therefore be chosen the same for all sufficiently close $t_*$, and we take $t_*+T_{\rm loc}>t_c$.

\emph{Step 3. Agreement below the cone.} Take the ingoing null cap through $\{u=u_0,\ r=r_0+\varepsilon\}$ for the metric of the known extension $\tilde{\mathbf w}$. Work in the collar where it is smooth and consider the region below $\mathcal N$, to the past of the cap and above $\Sigma_{t_*}$. The difference $z=\mathbf w-\tilde{\mathbf w}$ in independent components satisfies a linear equation with principal coefficients $\mathbf A^\mu(\tilde{\mathbf w})$. Indeed, subtracting the two equations puts the coefficient difference times $\partial_\mu\mathbf w$ in the source, which is linear in $z$ with bounded coefficients. The initial difference is zero and $b(z)=0$ on the tube. For this principal operator the outgoing fluxes on $\mathcal N$ and the cap are nonnegative, using the full current as in Sec.~\ref{sec:charproblem}. The energy estimate on successive $t$-slices gives $z=0$ below $\mathcal N$. Smoothness gives agreement to all orders on the cone segment $r_0\le r\le r_0+\varepsilon$.

\emph{Step 4. Evolution above the cone.} In the smaller collar above $\mathcal N$ the source $\mathbf F$ vanishes and $\mathbf g$ gives the physical boundary data. Step~3 gives the prescribed cone values. Theorem~\ref{res:estimate} gives uniqueness. The constraint quantities vanish on $\mathcal N$, and their boundary values satisfy the dissipative conditions of Theorem~\ref{res:spacelike}(ii). The constraint energy estimate of Secs.~\ref{sec:constraints} and \ref{sec:nlconstraints} then gives $\mathbf C=0$. If the supplementary equations hold on $\mathcal B$, the metric solves the Einstein equations.

For the linear problem fix a finite $t_1$. The intersection of $\mathcal V$ with the initial cone is the compact segment $r_0\le r\le\lambda(t_1-u_0)$. The linear radial equations of Lemma~\ref{res:jets} determine the transverse derivatives on the whole segment. Extend the smooth data slightly beyond its upper end and take $\psi=1$ on the segment in Step~1. The smooth coefficients may also be extended off the wedge, keeping the slice energy positive and the flux through $u=\mathrm{constant}$ nonnegative. The linear spacelike problem with these extended coefficients and sources continues to $t_1$ by the energy estimate, since the weights and boundary estimate can be chosen uniformly on the finite tube. To compare below the cone one can integrate over $u\le u_0$ up to successive $t$-slices, using the extension in $r$ and finite propagation. There the forced solution agrees with $\tilde{\mathbf w}$, as in Step~3. It therefore takes the data on the whole cone segment and solves the homogeneous equations throughout $\mathcal V$. $\square$

\bibliography{references}
\end{document}